\documentclass[a4paper,fleqn]{cas-dc}

\usepackage[numbers,sort&compress]{natbib}

\usepackage[cal=euler]{mathalpha}

\usepackage{amsmath}
\usepackage{booktabs}
\usepackage{array}
\usepackage{longtable}
\usepackage{pdflscape}

\usepackage{tabularx}
\usepackage{cuted}
\usepackage{caption}
\usepackage{subcaption}

\usepackage{algorithm}
\usepackage{algpseudocode}

\usepackage{microtype}
\usepackage{float}

\newcommand{\betaproj}{\beta}
\newcommand{\betaKL}{\beta_{\mathrm{KL}}^{}}

\AddToHook{env/table/begin}{}
\AddToHook{env/table*/begin}{}
\AddToHook{env/figure/begin}{}
\AddToHook{env/figure*/begin}{}

\ExplSyntaxOn
\IfFileExists{thumbnails/cas-email.jpeg}{}{\bool_gset_true:N \g_stm_nologo_bool}
\ExplSyntaxOff

\begin{document}
\let\WriteBookmarks\relax

\shorttitle{CVAE-Based Material Selection for TPS Design}
\shortauthors{\rmfamily A. M. Mirzendehdel}

\title[mode=title]{Temperature-Dependent Material Selection for Thermal Protection System Design Using Conditional Variational Autoencoders}

\author[1]{Amir M. Mirzendehdel}[orcid=0000-0002-4407-1877]
\cormark[1]
\ead{amirzend@ku.edu}
\ead[url]{https://ae.ku.edu/people/amir-mirzendehdel}

\credit{Conceptualization, Methodology, Software, Validation,
Formal analysis, Investigation, Data curation, Visualization,
Writing -- original draft, Writing -- review \& editing}

\affiliation[1]{
    organization={Department of Aerospace Engineering, University of Kansas},
    addressline={1530 W. 15th Street},
    city={Lawrence},
    statesep={},
    state={KS},
    postcode={66045},
    country={USA}
}

\cortext[1]{Corresponding author.}

\begin{abstract}
Thermal protection systems (TPS) are critical to protecting aerospace vehicles from extreme temperatures during atmospheric entry. Their thermal response is inherently nonlinear due to temperature-dependent material properties and radiative heat transfer. As temperature evolves in space and time, each material traces a trajectory in property space rather than occupying a fixed point. Conventional representations, such as lookup tables, capture this variation but are difficult to integrate into automated, gradient-based material selection. We introduce a conditional variational autoencoder (CVAE) that represents each material by a fixed set of latent coordinates while treating temperature as an explicit conditioning variable. Coupling this representation with a differentiable thermal solver enables simultaneous optimization of material selection and geometry, with layer thicknesses serving as the geometric design variables in this work. Numerical examples demonstrate that designs optimized using room-temperature properties can lead to an incorrect assessment of whether a design satisfies the rear-surface temperature limit. All three resulting designs exceeded the allowable rear-surface temperature by 1.8-14.0 K. For multilayer systems, the proposed method recovered the same material sequences as exhaustive search, with relative differences in insulation mass below 0.01\% and a computational speedup of 16.8× for the four-sublayer configuration. Extending the formulation to continuously graded materials further recovered the optimal material sequence without prescribing the number or ordering of distinct material regions, with an insulation mass difference below 0.02\%.
\end{abstract}


\maketitle
\makeatletter
\let\savedoddhead\@oddhead
\let\savedevenhead\@evenhead
\pagestyle{first}
\let\@oddhead\savedoddhead
\let\@evenhead\savedevenhead
\makeatother
 
\section{Introduction}
\label{sec:intro}

 \begin{figure*}[!t]
    \centering
    \begin{subfigure}[t]{\textwidth}
        \centering
        \includegraphics[width=\linewidth]{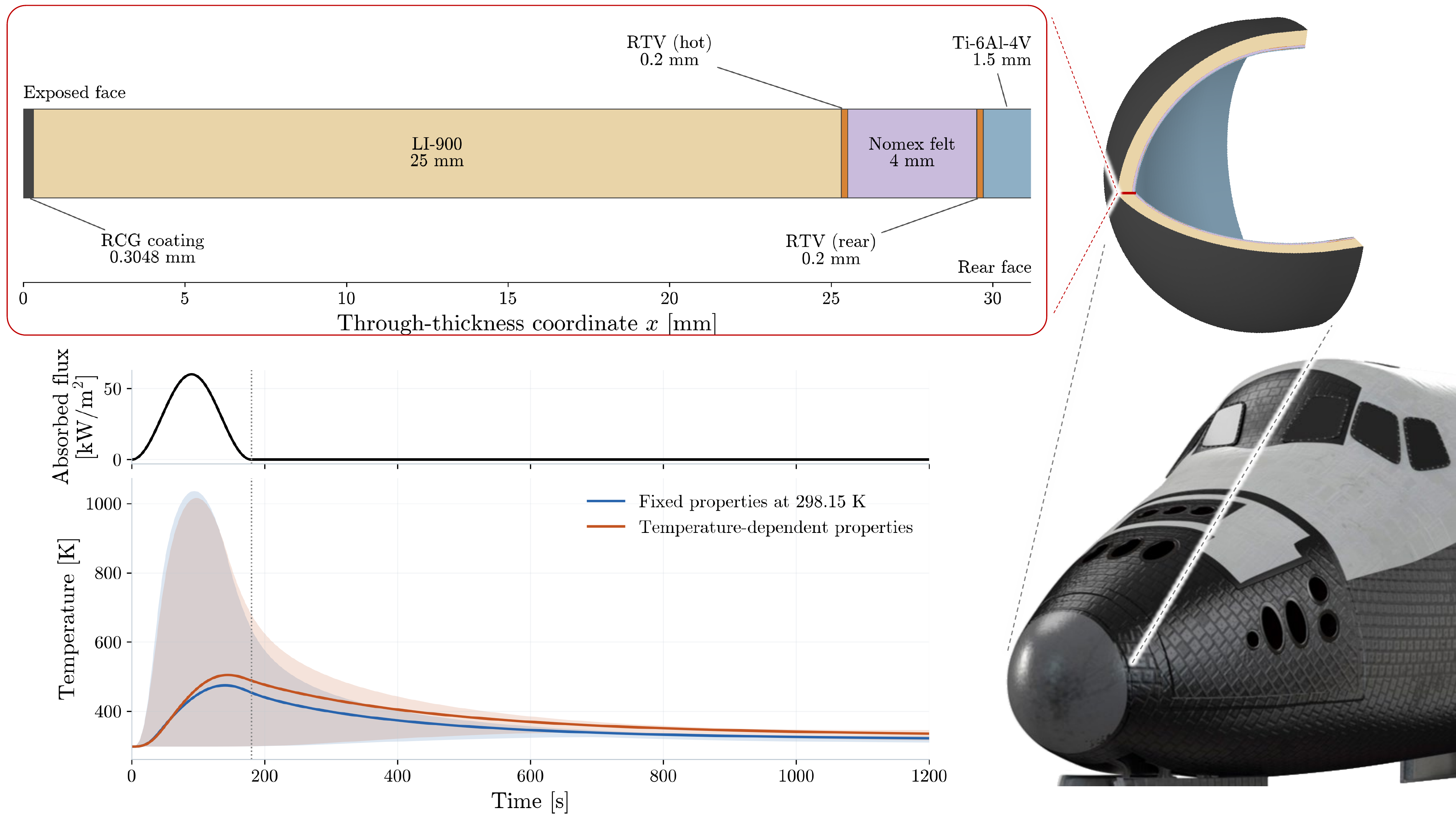}
        \caption{}
        \label{fig:tps3d_stack1d}
    \end{subfigure}
 
    \begin{subfigure}[t]{0.8\textwidth}
        \centering
        \includegraphics[width=\linewidth]{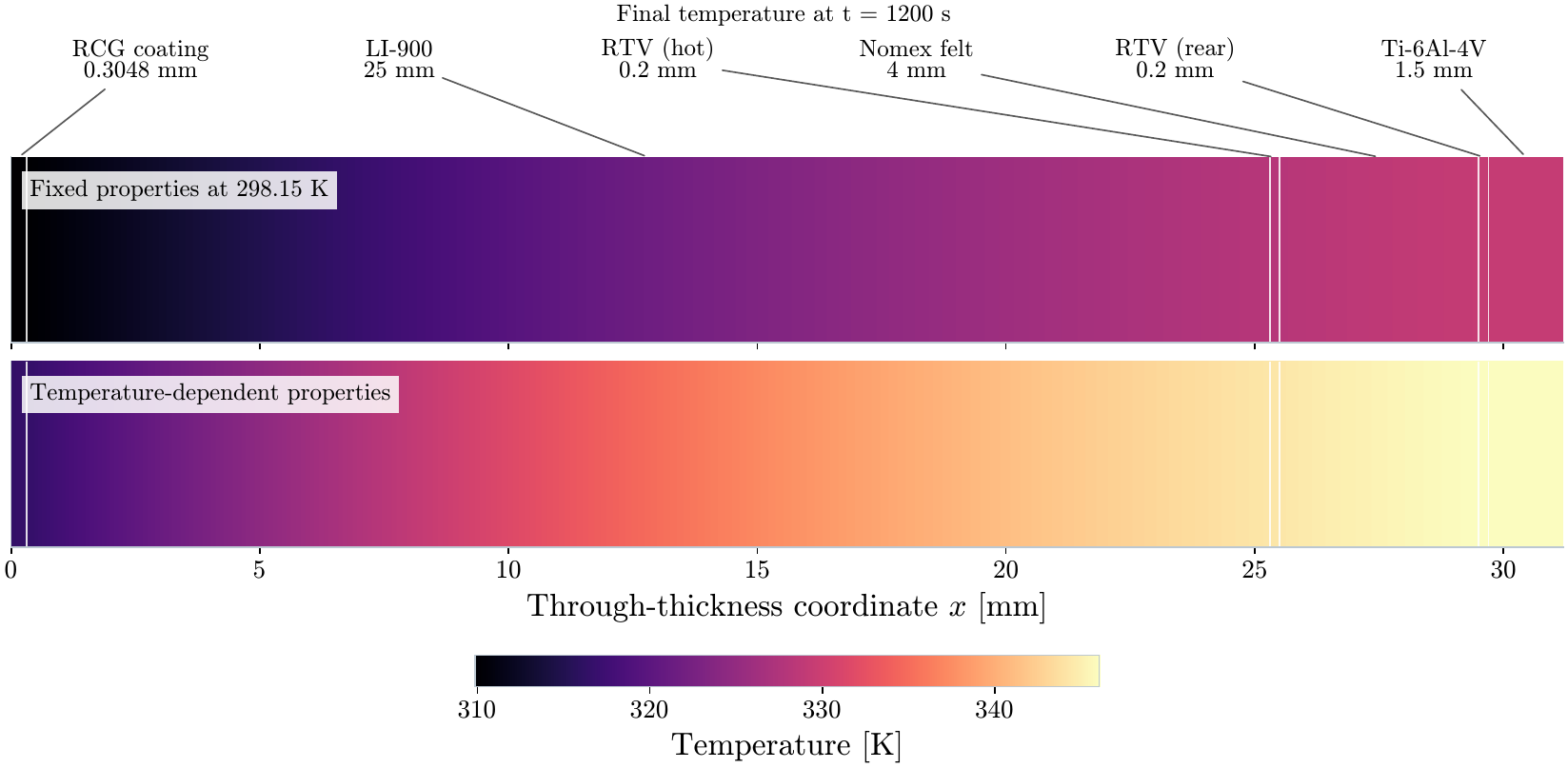}
        \caption{}
        \label{fig:temp1d_nonlin_lin}
    \end{subfigure}

\caption{Influence of temperature-dependent material properties on the transient thermal response of a multilayer TPS. (a) Layer configuration, thermal loading, and temperature histories. (b) Through-thickness temperature distributions at \(t=1200\) s. The solid curves represent the through-thickness average temperature, while the shaded bands indicate the range between the minimum and maximum temperatures within the stack.}
    \label{fig:tps_example}
\end{figure*}

Structures such as hypersonic leading edges, gas-turbine hot sections, and atmospheric re-entry thermal protection systems (TPS) must function across wide temperature ranges \cite{padture2002thermal,venkatapathy2009thermal,wyatt2024ultra,uyanna2020thermal}. Material selection for these systems therefore depends not only on properties at a nominal temperature, but on how those properties evolve throughout the operating interval. 
Classical material selection methods, including Ashby charts, provide an effective means of comparing material families through combinations of mechanical, thermal, economics, and environmental properties~\cite{ashby2000multi,jahan2010material,holloway1998materials}. However, these comparisons are typically performed at a fixed temperature. Temperature dependence is commonly addressed through separate property tables, charts at selected temperatures, or empirical models, which make it difficult to represent and compare the full evolution of multiple properties over a continuous thermal range.

A more complete picture would treat each material not as a single point in property space but as a \emph{trajectory} parametrized by temperature. Under this view, material selection over an interval becomes a question of both performance and evolution, specifically whether materials remain in the desirable regions of the property space, retain acceptable worst-case performance, and exhibit stable behavior as temperature changes. Conventional multi-criteria material-selection methods use weighted, distance-based, or hierarchical ranking schemes to combine competing attributes~\cite{rao2008decision,athawale2012material}, but generally operate
on fixed tabulated values and do not directly represent their continuous evolution with temperature.

To illustrate the importance of temperature-dependent properties, consider the idealized multilayer TPS shown in Fig.~\ref{fig:tps3d_stack1d}, inspired by ceramic-tile thermal protection systems~\cite{myers2000parametric}. The assembly comprises an external reaction-cured glass (RCG) coating, LI-900 silica insulation, RTV silicone adhesive, a Nomex felt strain-isolation pad, a second adhesive layer, and a Ti-6Al-4V backing. 

Its thermal response is modeled using one-dimensional through-thickness heat conduction, motivated by the close agreement between one- and two-dimensional transient thermal analyses reported by Myers et al.~\cite{myers2000parametric} for similar ceramic-tile configurations. The exposed surface is subjected to a representative squared-sine heating pulse with a peak absorbed heat flux of \(60\,\mathrm{kW\,m^{-2}}\) and a duration of \(180\,\mathrm{s}\), followed by radiative cooling.

Figure~\ref{fig:tps3d_stack1d} compares predictions using material properties fixed at \(298.15~\mathrm{K}\) with those using temperature-dependent conductivity and specific heat obtained by piecewise-linear interpolation of published engineering tables~\cite{myers2000parametric}. Both cases use identical thermal loading and boundary conditions. Despite similar peak surface temperatures, the temperature-dependent model predicts higher spatially averaged and interior temperatures, particularly during cooling. This difference remains evident in the through-thickness temperature distributions at \(t=1200\,\mathrm{s}\), shown in Fig.~\ref{fig:temp1d_nonlin_lin}. Consequently, neglecting temperature dependence may lead to an overestimation of thermal protection performance, with direct implications for material selection and layer sizing.
\subsection{Related Work}
Material selection and structural optimization have traditionally been treated as separate tasks. Designers first identify candidate materials based on their properties and the design requirements~\cite{ashby2024materials}. Structural optimization methods, such as multimaterial topology optimization, then determine the spatial distribution of materials from this prescribed set~\cite{stegmann2005discrete,mirzendehdel2015pareto,chandrasekhar2023frc}. However, the preferred material often depends on component shape, motivating the joint optimization of material choice and geometry~\cite{ashby1991overview}. Gradient-based co-optimization of material choice and geometry in TPS design requires a continuous, differentiable material representation that captures how thermal properties vary with temperature.

Variational autoencoders (VAEs) offer a way to construct such a representation by encoding high-dimensional data in a low-dimensional, continuous latent space~\cite{kingma2013auto}. In materials research, these models have been used to explore material databases~\cite{sridhara2025visual}, characterize process–microstructure relationships~\cite{sundar2020database}, and guide microstructure~\cite{kim2021exploration} and molecular design~\cite{gomez2018automatic,sanchez2018inverse}. Transformer-based models have also linked composition, processing, structure, and properties for material screening, property prediction, and inverse design~\cite{chaudhari2024alloybert,ni2025end,guduru2025ductgpt}.
Differentiable latent spaces have also enabled joint optimization of material choice and geometry~\cite{chandrasekhar2022integrating}, including material selection and topology optimization for transient thermal energy storage with phase-change materials~\cite{padhy2026tomatoes}.
For TPS design, an additional challenge is to capture how multiple thermal properties vary together over the temperature range experienced by each layer.

Existing data-driven approaches account for temperature in several ways. For example, deep-learning surrogates have been developed for temperature-dependent phase prediction in refractory multi-principal-element alloys~\cite{shargh2025temperature}, and recent language models have learned relationships among alloy composition, temperature, and phase information~\cite{oikawa2026alloym}. 
Temperature-dependent molecular representations have likewise been introduced for predicting multiple physicochemical properties using thermodynamics-informed neural architectures~\cite{ren2026learning}. 

Temperature-dependent properties are well established in thermal analysis, with experimental data available through databases such as NIST and NASA's TPSX~\cite{nistZ00322,nasatpsx}. In thermal insulation, effective conductivity can depend strongly on temperature due to coupled conduction and radiation~\cite{daryabeigi2003heat}. Temperature-dependent material properties have also been incorporated into topology optimization of thermoelastic structures~\cite{tang2023topology} and nonlinear heat conduction problems~\cite{sun2026multi}. Multimaterial optimization has further been extended to transient heat conduction, where both conductivity and heat capacity influence the optimal material distribution~\cite{ogawa2024multimaterial}. 
For TPS design, numerical tools such as NASA's FIAT predict transient thermal response in multilayer systems~\cite{chen1999ablation}. 
For a prescribed set of materials, these analyses support thermal sizing by predicting whether a given insulation thickness satisfies the temperature limit. Extending the optimization to material choice requires a way to vary the thermal property curves continuously as the design changes.

Conditional variational autoencoders (CVAEs)~\cite{sohn2015learning} can represent temperature-dependent material properties by treating temperature as a conditioning variable. In this paper, the encoder maps each material's thermal property data to a fixed set of latent coordinates. The thermal decoder uses these coordinates and a specified temperature to evaluate conductivity and specific heat capacity. Varying the temperature at fixed latent coordinates traces the material's trajectory in thermal property space. Coupling this representation with a transient thermal solver allows a gradient-based optimizer to vary material choice and layer thickness together while accounting for the temperature history of each layer.

\subsection{Contributions and Outline}

We develop a computational framework for optimizing non-ablative multilayer TPS with temperature-dependent material properties. Our framework makes four main contributions:

\begin{enumerate}
    \item \textbf{Differentiable material representation.}
    We develop a CVAE that assigns each material a fixed set of latent coordinates and uses temperature to decode its thermal conductivity and specific heat capacity. We introduce a discrepancy correction to recover the database property curves at the corresponding latent coordinates. The correction is constructed separately for each functional role using its eligible materials in our database.
    \item \textbf{Family-guided data augmentation.}
    We introduce a rule-based procedure that reconstructs incomplete thermal-property trajectories using reference values for the target material and temperature-dependent trends from materials within the same family. Starting from 25 materials with consistent, source-supported thermal-property sets, this procedure enables the inclusion of ten additional partially characterized materials, expanding the CVAE training database to 35 materials.
    \item \textbf{Differentiable nonlinear thermal solver.}
    We develop a transient heat-transfer solver that accounts for temperature-dependent conductivity and specific heat capacity, as well as nonlinear surface radiation. We use an implicit adjoint to compute sensitivities of the thermal response to the material design variables and layer thicknesses.
    \item \textbf{Integrated material and thickness optimization.}
    We formulate a joint optimization problem that couples the learned material representation with the differentiable thermal solver to minimize TPS areal mass subject to a rear-surface temperature limit. The formulation enables simultaneous material selection, layer sequencing, and thickness optimization. We further extend the framework to continuously graded material distributions and investigate the recovery of discrete material configurations through material-weight projection.
\end{enumerate}

The remainder of the paper is organized as follows. Section~\ref{sec:materialDB} introduces the material database and its thermal-property coverage. Section~\ref{sec:material_models} describes the thermal-property modeling and data augmentation methodology. Section~\ref{sec:cvae} explains the CVAE formulation, training methodology, and characteristics of the learned material space. Section~\ref{sec:thermal_solver} describes the differentiable transient thermal solver, and Section~\ref{sec:optimization} formulates the integrated material and thickness optimization problem. Section~\ref{sec:results} presents four numerical studies investigating material-geometry coupling, the influence of temperature-dependent material properties, multilayer material sequencing, and continuously graded material distributions.
Sections~\ref{sec:discussion} and ~\ref{sec:conclusions} discuss the limitations and summarize the main findings, respectively.
\section{Material Database}\label{sec:materialDB}

\begin{figure}[pos=!tbp]
    \centering
    \includegraphics[width=\linewidth]{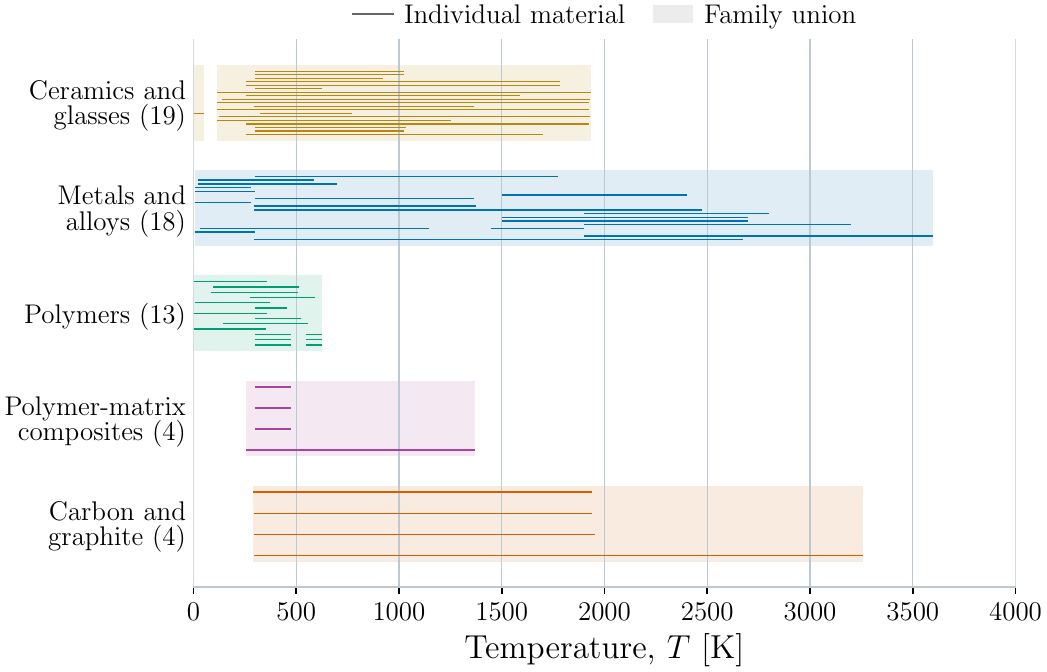}
    \caption{Material family thermal coverage. }
    \label{fig:family_temperature_coverage}
\end{figure}

A material database is assembled to support multilayer TPS selection and optimization by compiling thermal-property data from government reports, CC BY publications, and publicly available manufacturer data sheets. Source citations, extraction locations, and processing and reuse notes are retained for traceability.
As summarized in Table~\ref{tab:thermal_coverage}, the database covers 58 distinct materials across five families: 19 ceramics and glasses, 18 metals and alloys, 13 polymers, four polymer-matrix composites, and four carbon and graphite materials. 
Ceramics and glasses include ceramic fibrous insulation, rigid ceramic tiles, silica aerogel composites, alumina, SiOC, and ceramic/glass coatings. Metals and alloys include aluminum and titanium alloys, steels, nickel-based alloys, and refractory metals and alloys. 
Polymers include polyethylene grades, synthetic polyisoprene, silicone adhesives, PEEK, PEKK, and three polyetherimide-based grades (ULTEM 1000, ULTEM 9075, and ULTEM CRS 5001).
Polymer-matrix composites include RTV-coated Nomex felt and carbon-fabric/polyethersulfone composites. 
Carbon and graphite include isotropic graphite and carbon-carbon composites. Figure \ref{fig:family_temperature_coverage} illustrates the thermal coverage for each material family.

Thermal conductivity data are available for 44 materials (including two with only interval-average measurements), caloric properties for 42, and density for 44. Of the 31 materials with all three property types represented, 25 have consistent thermal-property sets, defined here as conductivity, specific heat capacity or enthalpy, and density corresponding to a compatible material state over a common temperature interval~\cite{bentz2007thermal}. For the three ULTEM grades, temperature-dependent thermal conductivity and specific heat capacity measurements are combined with nominal densities reported by the manufacturer for the corresponding resin grades. These 25 materials constitute the \textit{source-supported database} used for thermal-property modeling and data augmentation.

For the studies presented in this paper, the thermal properties of interest are thermal conductivity \(k(T)\), specific heat capacity \(c_p(T)\), or equivalently specific enthalpy \(h(T)\), and density \(\rho\). Furthermore, we focus on non-ablative TPS, with density approximated by a constant reference value, neglecting its temperature dependence. 

\begin{table}[pos=!tbp]
\centering
\small
\setlength{\tabcolsep}{3pt}
\caption{Thermal-property coverage by material family. $N$ denotes the number of distinct material names.}
\label{tab:thermal_coverage}
\begin{tabularx}{\columnwidth}{@{}lXccccc@{}}
\toprule
ID & Material family & $N$ & $k$ & $c_p/h$ & $\rho$ & {Consistent sets} \\
\midrule
F1 & Ceramics and glasses      & 19 & 19 & 13 & 19 & 9 \\
F2 & Metals and alloys         & 18 & 10 & 12 & 10 & 6 \\
F3 & Polymers                  & 13 &  8 & 13 &  11 & 6 \\
F4 & Polymer-matrix composites &  4 &  4 &  1 &  1 & 1 \\
F5 & Carbon and graphite       &  4 &  3 &  3 &  3 & 3 \\
\midrule
   & Total                    & 58 & 44 & 42 & 44 & 25 \\
\bottomrule
\end{tabularx}
\end{table}

\section{Thermal Property Modeling and Data Augmentation} \label{sec:material_models}

For multilayer TPS design, we consider three principal functional roles: (1) thermal insulation to reduce heat transfer, (2) adhesives and strain-isolation materials to bond adjacent layers and accommodate differential thermal expansion, and (3) structural backing materials to provide mechanical support. The selection and optimization of materials for these roles require consistent thermal property models over the relevant temperature ranges.

Given the limited and uneven temperature coverage of the available data, we construct temperature-dependent thermal-property trajectories for the 25 materials with consistent property sets identified in Section~\ref{sec:materialDB}. Published correlations and piecewise-linear interpolation of tabulated measurements are used to represent the source-supported properties. For family-guided data augmentation, empirical correlations are additionally fitted where sufficient data are available. The corresponding expressions and their applicability are summarized in Table~\ref{tab:thermal_augmentation} in Appendix~\ref{app:models_and_rules}. 

We compare the fitted thermal conductivity and specific heat capacity curves with piecewise linear interpolations of the tabulated source data. We accept fits with a root-mean-square (RMS) relative error below 5\% and a maximum absolute relative error below 15\%. The tighter RMS tolerance ensures overall agreement with the source data, while the larger maximum error tolerance accommodates localized deviations without allowing excessive errors at individual temperatures. All fitted properties must remain positive throughout their applicable temperature ranges.

For partially characterized materials, we introduce a family-guided augmentation procedure. It leverages the temperature-dependent behavior of related materials (i.e., from the same family as specified in Table~\ref{tab:thermal_coverage}) to reconstruct incomplete thermal conductivity and specific heat capacity trajectories. 
Specifically, to accommodate different property magnitudes between materials, the procedure combines the normalized property curves of materials belonging to the same family and scales them to match the reference properties of the target material.
Further, the reconstruction is restricted to the common supported temperature interval of the selected donors, which must contain the target reference temperature. Reference density is obtained directly from available source data and is treated as constant. To prevent the accumulation of errors through successive reconstructions, augmented materials are excluded from the donor pool.

For a target property \(q\in\{k,c_p\}\), we evaluate donor similarity by comparing the temperature-dependent behavior of the target and donor materials. Each property curve is normalized by its value at a common reference temperature, referred to as the\textit{ anchor temperature} \(T_a\). A property is included in the comparison only if target data are available at \(T_a\) and at least one other temperature. We denote the set of these properties by \(\mathcal{P}\subseteq\{k,c_p\}\). 

For each property \(p\in\mathcal{P}\), the comparison is performed at \(N_p\) temperatures \(T_{p,j}\) within the common temperature interval supported by all donors. The squared distance between donor $i$ and target $\ast$ is defined as
\begin{equation}
\delta_i^2=\frac{1}{|\mathcal{P}|}\sum_{p\in\mathcal{P}}
\frac{1}{N_p}\sum_{j=1}^{N_p}
\left[
\ln\left(
\frac{p_i(T_{p,j})/p_i(T_a)}
     {p_{\ast}(T_{p,j})/p_{\ast}(T_a)}
\right)
\right]^2.
\label{eq:donor_distance}
\end{equation}

Here, \(|\mathcal{P}|\) denotes the number of properties used in the comparison. The distance \(\delta_i\) quantifies the discrepancy between the normalized temperature-dependent behavior of the donor and target materials. Averaging first over temperatures and then over properties ensures that each property contributes equally, irrespective of the number of available measurements.
The logarithmic ratios provide a dimensionless measure of dissimilarity in temperature-dependent behavior. Constant density and properties available only at the reference temperature are excluded from the distance calculation because they provide no trajectory shape information. For heat-capacity reconstruction, conductivity derived from heat capacity is also excluded to prevent information leakage.

Donor weights are assigned using a Gaussian kernel with log-sum-exp normalization~\cite{blanchard2021accurately}:
\begin{subequations}
\begin{align}
\eta_i &= -\left(\frac{\delta_i}{\tau}\right)^2,\\
\omega_i &= \exp\left[\eta_i -
\operatorname{LSE}(\eta_1,\ldots,\eta_N)\right],\\
\operatorname{LSE}(\eta_1,\ldots,\eta_N)
&= \ln\left(\sum_{j=1}^{N}e^{\eta_j}\right).
\end{align}
\end{subequations}
Here, $N$ is the number of donors, and the bandwidth $\tau$ controls the sensitivity of the weights to normalized trajectory dissimilarity. We use $\tau=0.1$ throughout this paper. When no target trajectory shape information is available ($\mathcal{P}=\emptyset$), uniform weights $\omega_i=1/N$ are assigned.

The target property trajectory is reconstructed as a weighted combination of normalized donor trajectories, scaled to the known target value at the anchor temperature,
\begin{equation}
\widehat{q}_{\ast}(T)=q_{\ast}(T_a)
\sum_{i=1}^{N}\omega_i
\frac{q_i(T)}{q_i(T_a)}.
\label{eq:family_trajectory}
\end{equation}

This formulation preserves the target reference value exactly and ensures positivity for positive donor trajectories and target reference values. Additional target observations, when available, inform the donor weights.
The reconstructed property curve is obtained as a weighted average of the normalized donor curves, scaled by the target material’s reference value. Specific enthalpy is then obtained by integrating the reconstructed specific heat capacity with respect to temperature.
\begin{figure}[pos=t]
    \centering
    \includegraphics[width=\linewidth]{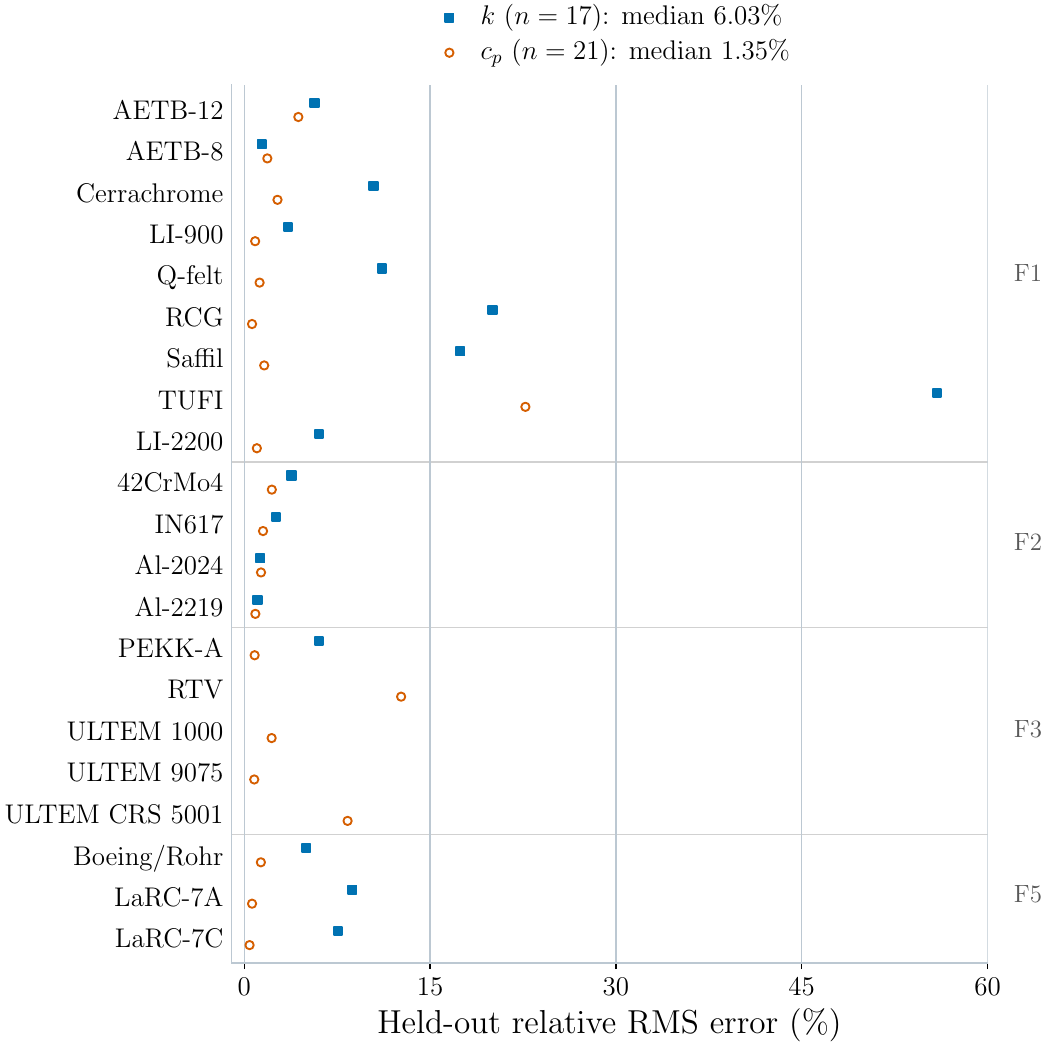}
    \caption{Held-out relative RMS errors for conductivity and heat-capacity reconstruction using anchor-normalized trajectory weighting.}
    \label{fig:holdout_reconstruction}
\end{figure}

Figure~\ref{fig:holdout_reconstruction} shows the reconstruction errors obtained through leave-one-out validation on the 25 source-supported materials. Each eligible material is excluded from the donor pool in turn. Alternating observations and the observation closest to 298.15 K are retained for reconstruction, while the remaining observations are withheld for evaluation. The median relative RMS errors are 6.03\% for thermal conductivity (17 materials, 53 withheld observations) and 1.35\% for specific heat capacity (21 materials, 56 withheld observations).

TUFI exhibits the largest reconstruction errors for both thermal conductivity and specific heat capacity. Its relatively large conductivity error is associated with an initial decrease in conductivity with temperature, a trend that is poorly represented by the available donor trajectories. Expanding the diversity of available property data and incorporating physics-based constitutive relations could improve reconstruction accuracy in such cases.

\begin{figure*}[pos=t]
    \centering
    \includegraphics[width=\linewidth]{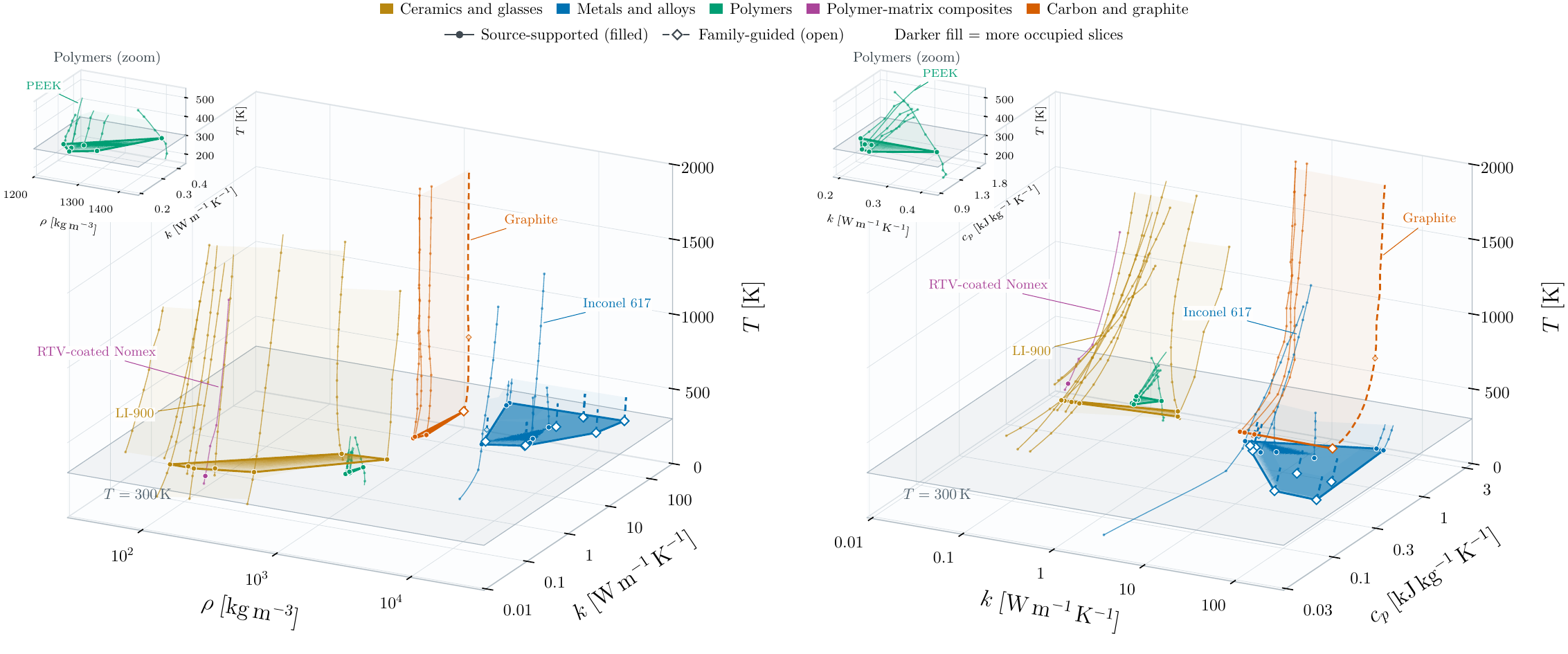}
    \caption{Temperature-dependent Ashby charts of density-conductivity (left) and conductivity-specific heat (right) for the expanded TPS database of 35 materials (25 source-supported and 10 family-guided property sets).}
    \label{fig:thermal_material_space}
\end{figure*}

Figure~\ref{fig:thermal_material_space} presents the corresponding temperature-dependent Ashby charts. The resulting expanded database contains 35 materials, including 25 source-supported and ten family-guided thermal-property sets. Reference densities are available from source data for all 35 materials. 

The trajectories reveal distinct temperature-dependent behavior across material families, with ceramics and carbon-based materials generally exhibiting broader temperature coverage than polymers. Family-guided augmentation primarily expands the coverage of metals and alloys near room temperature. The evolving material-property distributions highlight the limitations of conventional isothermal Ashby charts for material selection over broad temperature ranges. However, this representation of material space remains limited to a discrete set of property trajectories and does not provide a scalable, continuous, and differentiable framework to enable efficient exploration and optimization.  
\section{Temperature-Conditioned Variational Autoencoder}
\label{sec:cvae}

The objective of the latent representation is twofold: (1) to provide a compact, continuous, and differentiable representation of temperature-dependent material properties for gradient-based design optimization, and (2) to retain temperature as an explicit physical variable, allowing material properties to be evaluated as the temperature field evolves. 

\begin{figure*}[pos=t]
    \centering
    \includegraphics[width=0.85\linewidth]{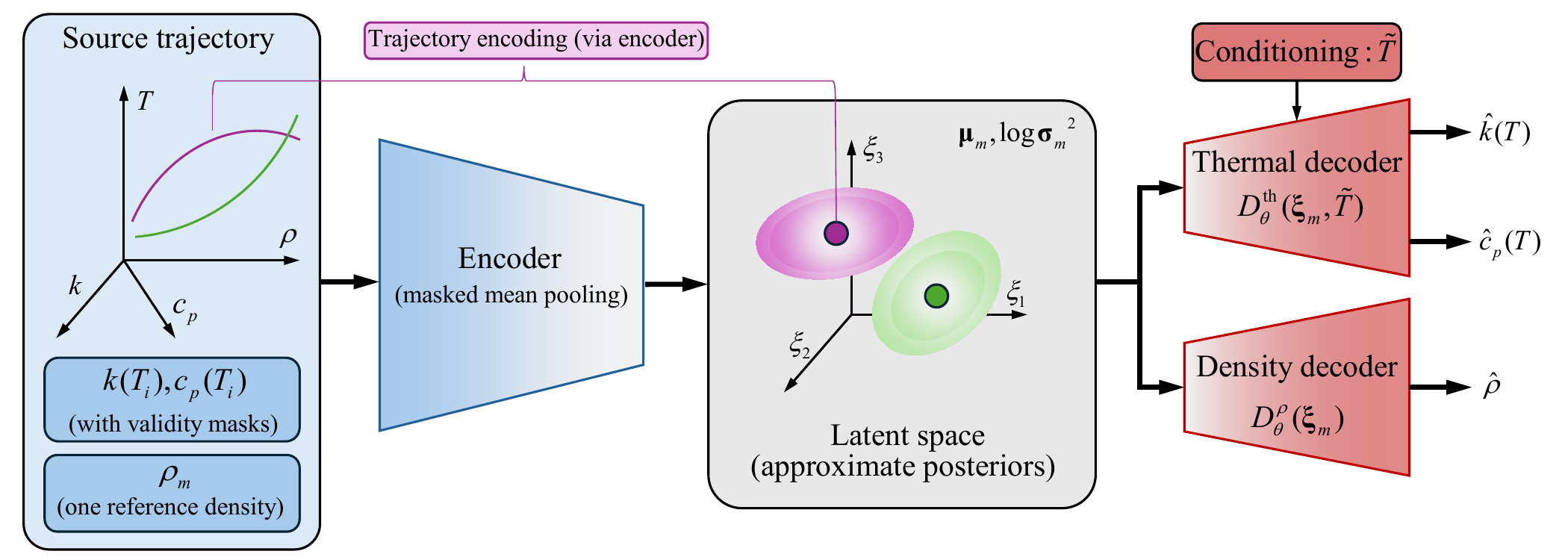}
    \caption{Schematic of the trajectory-level CVAE architecture, encoding thermal-property trajectories and reference density into a temperature-independent latent representation, with temperature-conditioned thermal decoding and separate density reconstruction.}
    \label{fig:encoder_decoder_schematic}
\end{figure*}

Figure \ref{fig:encoder_decoder_schematic} illustrates the proposed trajectory-level CVAE architecture. The encoder maps the temperature-dependent property trajectories and reference density of each material to a latent distribution, whose mean defines a single, temperature-independent point in the latent space. The latent coordinates and query temperature are supplied to the thermal decoder to reconstruct conductivity and specific heat capacity, while a separate decoder reconstructs density from the latent coordinates alone. This architecture separates material identity from the evolving thermal state, enabling continuous material exploration during design optimization.

\subsection{Conditional Latent Representation}
In this section, we explain the overall CVAE setup in three stages, namely, pre-processing, encoder, and decoder.

\paragraph{\textbf{Pre-processing.}}
Unlike a pointwise representation that encodes material properties at individual temperatures, the proposed formulation encodes the entire material-property trajectory, preserving material identity throughout transient thermal analysis. For each material, thermal conductivity and specific heat capacity are evaluated at 64 uniformly spaced temperatures over its supported temperature interval. These samples, together with a single reference density, constitute the material representation supplied to the encoder.

Temperature is normalized over the training domain as
\begin{equation}
\tilde{T}=\frac{T-T_{\min}}{T_{\max}-T_{\min}}.
\label{eq:normalized-temperature}
\end{equation}

Temperature bounds and property normalization parameters are determined exclusively from the training materials and recomputed independently for each cross-validation fold. Each material contributes a single density value when computing the corresponding normalization parameters.

To accommodate the broad range of thermal-property magnitudes, each positive thermal property $q\in\{k,c_p,\rho\}$ is
log-transformed and subsequently standardized prior to encoding as~\cite{koukaras2025data} 
\begin{equation}
y_q=\frac{\log_{10}q-\mu_q}{\sigma_q},
\label{eq:property-standardization}
\end{equation}
where \(\mu_q\) and \(\sigma_q\) are the mean and standard deviation of \(\log_{10}q\) computed over the training dataset, respectively.

\paragraph{\textbf{Encoder.}} 
Materials may differ in their temperature ranges, sampling densities, and availability of thermal-property data. For material $m$ at its $j$th temperature sample, binary masks $s_{k,mj}$ and $s_{c_p,mj}$ indicate whether conductivity and specific heat capacity values are respectively available.
The corresponding encoder input is
\begin{equation}
\mathbf{u}_{mj}=
\begin{bmatrix}
\tilde{T}_{mj} &
y_{k,mj} & y_{c_p,mj} &
s_{k,mj} & s_{c_p,mj}
\end{bmatrix}^{\top},
\label{eq:encoder-input}
\end{equation}
where each mask takes a value of one for a valid property observation and zero otherwise. Invalid property entries are masked.

Let \(\phi\) denote the trainable parameters of the encoder. A shared sample encoder \(F_\phi\) transforms each observation into a feature vector. These vectors are averaged over valid temperature samples to obtain a fixed-length representation of each material,
\begin{equation}
\mathbf{h}_m=\frac{\sum_j s_{mj}F_\phi(\mathbf{u}_{mj})}{\sum_j s_{mj}},
\label{eq:masked-pooling}
\end{equation}
where $s_{mj}=\max(s_{k,mj},s_{c_p,mj})$. This operation allows materials with different numbers of temperature samples to be represented using the same network~\cite{zaheer2017deep,garnelo2018conditional}. Here, all sampled trajectories contain valid conductivity and specific heat capacity values throughout their respective supported temperature intervals.

The resulting feature vector and standardized density are used to determine the parameters of the approximate posterior distribution,
\begin{equation}
(\boldsymbol{\mu}_m,\log\boldsymbol{\sigma}_m^2)=E_\phi(\mathbf{h}_m,y_{\rho,m}).
\label{eq:encoder}
\end{equation}
During training, a single latent vector is sampled for each material using the reparameterization
\begin{equation}
\boldsymbol{\xi}_m=\boldsymbol{\mu}_m+\boldsymbol{\sigma}_m\odot\boldsymbol{\epsilon}_m,
\qquad
\boldsymbol{\epsilon}_m\sim\mathcal{N}(\mathbf{0},\mathbf{I}),
\label{eq:reparameterization}
\end{equation}
where $\boldsymbol{\xi}_m\in\mathbb{R}^{d_z}$. For each existing material in the database, a deterministic latent representations is obtained using $\boldsymbol{\xi}_m=\boldsymbol{\mu}_m$.

\paragraph{\textbf{Decoder.}}
Let \(\theta\) denote the trainable parameters of the decoder. The decoder consists of two branches that predict the standardized values of thermal conductivity, specific heat capacity, and reference density for each material:
\begin{equation}
\begin{aligned}
[\hat{y}_{k,m}(T),\hat{y}_{c_p,m}(T)]^\top
&= D_\theta^{\mathrm{th}}(\boldsymbol{\xi}_m,\tilde{T}),\\
\hat{y}_{\rho,m}
&= D_\theta^\rho(\boldsymbol{\xi}_m).
\end{aligned}
\label{eq:decoder}
\end{equation}
Thermal conductivity and specific heat capacity depend explicitly
on temperature, while density is temperature-independent by
construction. The predicted standardized properties are transformed
back to physical units using
\begin{equation}
\hat{q}=10^{\mu_q+\sigma_q\hat{y}_q},
\qquad q\in\{k,c_p,\rho\}.
\label{eq:property-reconstruction}
\end{equation}

This formulation decouples material selection from the thermal state. The latent coordinates remain fixed as temperature changes during thermal analysis but can vary continuously during design optimization.

\subsection{Training Objective}

To prevent materials with longer or more densely sampled property trajectories from dominating training, reconstruction errors are averaged over the valid observations of each property and subsequently over materials. For $M$ training materials, the reconstruction loss is
\begin{equation}
\mathcal{L}_{\mathrm{rec}}^{}=\frac{1}{M}\sum_{m=1}^{M}\frac{1}{3}\sum_{q\in\{k,c_p,\rho\}}\frac{1}{n_{m,q}}\sum_{j\in\mathcal{J}_{m,q}}(y_{q,mj}-\hat{y}_{q,mj})^2,
\label{eq:reconstruction-loss}
\end{equation}
where $\mathcal{J}_{m,q}$ denotes the valid observations of property $q$ for material $m$, $n_{m,q}=|\mathcal{J}_{m,q}|$. Since each material has a single reference density, \(n_{m,\rho}=1\). This formulation gives equal weight to each material and each standardized property.

The approximate posterior distribution is regularized  toward a standard normal prior using the closed-form 
Kullback-Leibler (KL) divergence~\cite{kingma2013auto}, averaged over the $M$ materials,
\begin{equation}
\mathcal{L}_{\mathrm{KL}}^{}=\frac{1}{2M}\sum_{m=1}^{M}\sum_{i=1}^{d_z}\left(\mu_{mi}^2+\sigma_{mi}^2-\log\sigma_{mi}^2-1\right).
\label{eq:kl-loss}
\end{equation}

The training objective is
\begin{equation}
\mathcal{L}=\mathcal{L}_{\mathrm{rec}}^{}+\betaKL\mathcal{L}_{\mathrm{KL}}^{},
\label{eq:training-objective}
\end{equation}
where $\betaKL$ controls the balance between accurately reconstructing individual materials and regularizing the latent space to support interpolation between material representations.

\subsection{Model Selection}
\label{sec:model_selection}

To select specific model parameters, we performed a five-fold cross-validation study on the 25 source-supported materials identified in Section~\ref{sec:materialDB}. Family-guided augmentation reduces the mean relative RMS reconstruction errors for thermal conductivity and density by 10.3\% and 58.1\%, respectively, with a slight increase in the specific heat capacity error from 9.00\% to 9.34\%. Accordingly, the expanded database is adopted for subsequent studies.

The selected architecture comprises one hidden layer of 32 neurons with SiLU activation in the sample encoder and decoder branches, a latent dimension of three, and a total of 783 trainable parameters. A KL weight of $\betaKL=10^{-3}$ is selected to balance reconstruction accuracy and interpolation behavior. Details of the cross-validation procedure, architecture sensitivity, and training parameters are provided in Appendix~\ref{app:cvae}.

The final CVAE is trained on all 35 materials, comprising 25 source-supported and ten family-guided thermal-property sets. The mean relative RMS reconstruction errors over the training materials are 9.60\%, 6.93\%, and 2.10\% for thermal conductivity, specific heat capacity, and density, respectively. These errors correspond to the uncorrected CVAE predictions and motivate the discrepancy correction introduced in Section~\ref{sec:discrepancy_correction}.

\subsection{Characteristics of the Learned Material Space}

\begin{figure}[pos=!tbp]
    \centering
    \includegraphics[width=\linewidth]{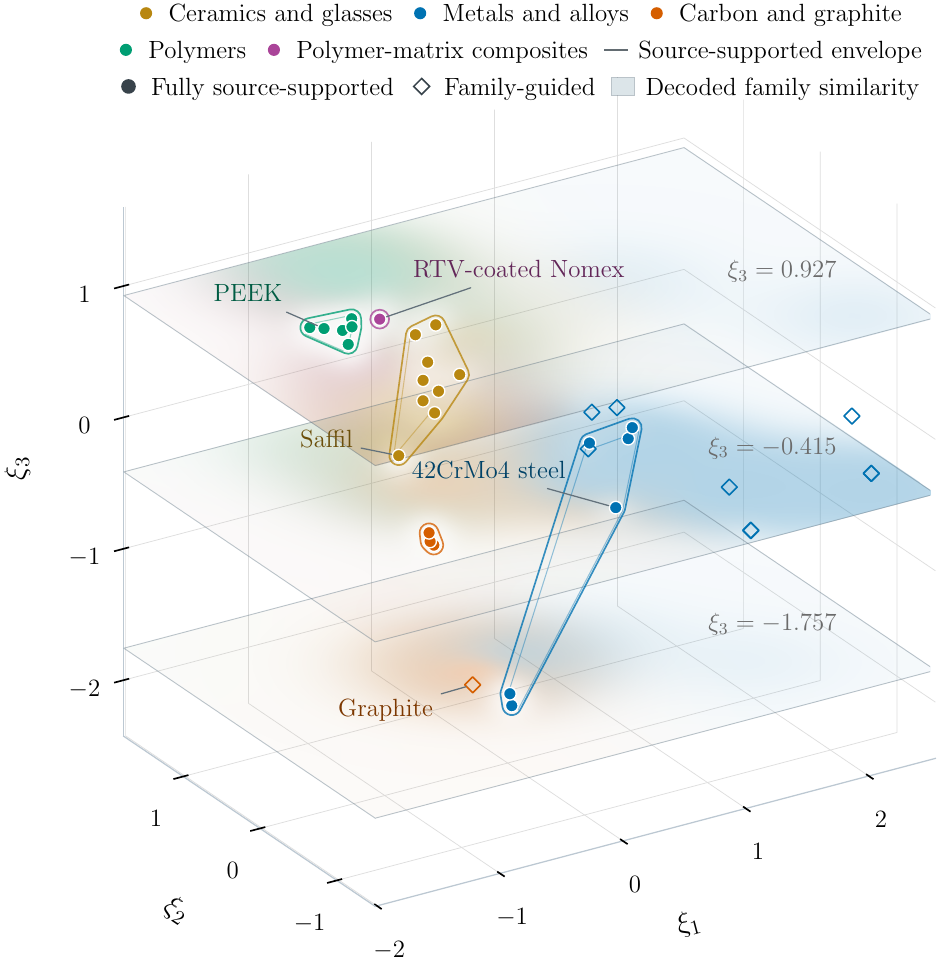}
    \caption{Three-dimensional encoded thermal-material space of 35 material representations, with source-supported family envelopes and cross-sectional color fields illustrating continuous transitions in decoded thermal-property similarity.}
    \label{fig:encoded_latent_space}
\end{figure}

Figure \ref{fig:encoded_latent_space} presents the three-dimensional latent space, which permits direct visualization of the encoded material representations without further dimensionality reduction. Each material, characterized by its temperature-dependent thermal conductivity and specific heat capacity trajectories and reference density, is represented by a single temperature-independent point. Although material-family labels are excluded from the CVAE training objective, the encoded representations exhibit distinct family-specific distributions, with polymers occupying a relatively compact region and metals and alloys spanning a broader region. The family-guided representations extend the coverage of the encoded material space, particularly for metals and alloys. The cross-sectional colors reflect similarities in temperature-dependent thermal properties, with known material families providing reference colors to illustrate continuous transitions between families.

\begin{figure*}[pos=t]
    \centering
    \includegraphics[width=\linewidth]{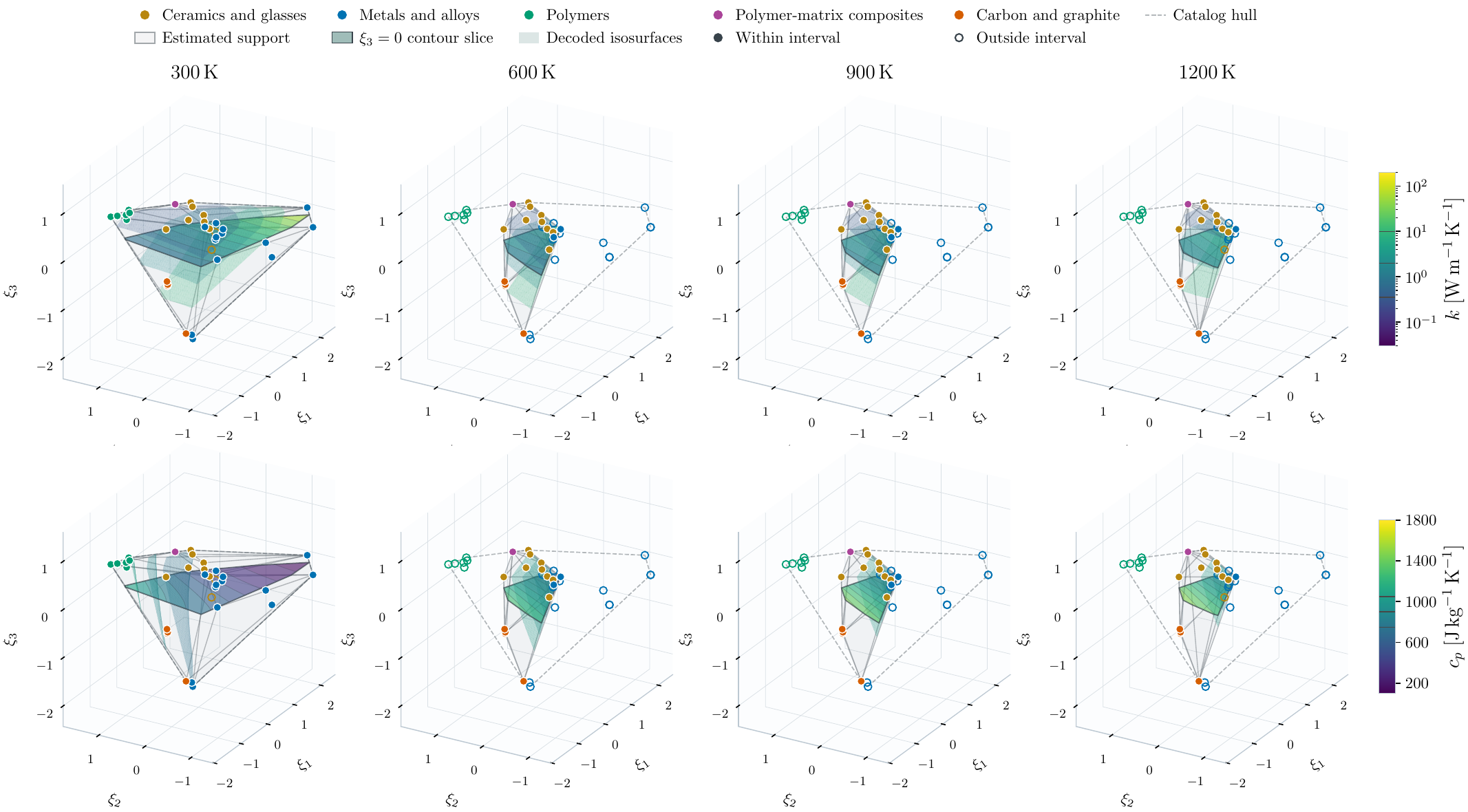}
    \caption{Decoded thermal conductivity \(k\) (top) and specific heat capacity \(c_p\) (bottom) in the three-dimensional latent space at 300, 600, 900, and 1200 K. Isosurfaces and contour slices at \(\xi_3=0\) are restricted to the convex hull of materials supported at each temperature (filled markers). Dashed boundaries indicate the convex hull of all 35 encoded materials.}
    \label{fig:decoded_k_cp_combined}
\end{figure*}

Figure \ref{fig:decoded_k_cp_combined} demonstrates the dependence of the decoded material properties on temperature. To this end, we evaluated the trained CVAE decoder on a \(65^3\) regular grid in the original latent coordinates \((\xi_1,\xi_2,\xi_3)\) at 300, 600, 900, and 1200 K.  The resulting thermal conductivity and specific heat capacity fields are shown through fixed-level isosurfaces and cross-sectional contours at \(\xi_3=0\). 
The position of each material in the latent space remains fixed, but the region over which properties are plotted depends on the availability of material data at each temperature.

The most pronounced change between 300 and 600 K is the contraction of the estimated material-support region. The number of eligible materials decreases from 33 to 16, primarily due to the exclusion of polymers and several metals and alloys. The support region remains unchanged between 600 and 900 K, allowing the temperature dependence of the decoded properties to be examined independently of changes in catalog coverage. At 1200 K, the number of eligible materials decreases to 14.

\subsection{Decoded Property Discrepancy Correction}
\label{sec:discrepancy_correction}

As discussed in Section~\ref{sec:model_selection}, some level of reconstruction discrepancy remain at the latent coordinates of source-supported materials even after training the CVAE on the complete database. These discrepancies can affect material ranking, constraint satisfaction, and optimal designs. To reproduce known material properties while preserving continuous material exploration, we introduce a radial basis function (RBF) correction field that interpolates reconstruction errors without retraining the CVAE, following discrepancy correction methods in multifidelity surrogate modeling~\cite{march2012provably,wu1993local}.

Let $\hat{q}(\boldsymbol{\xi},T)$ denote a thermal property predicted by the CVAE, where $q\in\{k,c_p,\rho\}$. The corrected property is expressed as
\begin{equation}
q^*(\boldsymbol{\xi},T)=\hat{q}(\boldsymbol{\xi},T)\exp\left[\Delta_q(\boldsymbol{\xi},T)\right],
\label{eq:corrected_property}
\end{equation}
where $\Delta_q$ is the correction field. A multiplicative correction is adopted to preserve the positivity of the decoded properties and accommodate differences in property magnitudes across material families. Equivalently, the correction is additive in logarithmic property space,
\begin{equation}
\ln q^*(\boldsymbol{\xi},T)=\ln\hat{q}(\boldsymbol{\xi},T)+\Delta_q(\boldsymbol{\xi},T).
\end{equation}

It is important to note that the correction is not a single universal function. For each functional role, the correction field is constructed using the \(N_{c,r}\) admissible source-supported materials associated with the role \(r\). At their corresponding latent coordinates, the correction field is required to reproduce the known reconstruction discrepancies,
\begin{equation}
\Delta_q(\boldsymbol{\xi}^{(j)},T)=e_{q,j}(T), \qquad j=1,\ldots,N_{c,r}.
\end{equation}

For an existing material $j$ in the database, with encoded coordinates $\boldsymbol{\xi}^{(j)}$ and reference property model $q_j^{\mathrm{ref}}(T)$, the required correction is
\begin{equation}
e_{q,j}(T)=\ln\left(\frac{q_j^{\mathrm{ref}}(T)}{\hat{q}(\boldsymbol{\xi}^{(j)},T)}\right).
\label{eq:catalog_residual}
\end{equation}
A positive correction indicates that the CVAE underestimates the reference property, while a negative correction indicates an overestimation. The objective is to construct a smooth correction field throughout the latent space that reproduces these corrections at the catalog coordinates.

For a set of $N_{c,r}$ source-supported materials, the correction field is expressed as a linear combination of radial basis functions,
\begin{equation}
\Delta_q(\boldsymbol{\xi},T)=\sum_{j=1}^{N_{c,r}}a_{q,j}(T)\phi\left(\|\boldsymbol{\xi}-\boldsymbol{\xi}^{(j)}\|\right),
\label{eq:rbf_correction}
\end{equation}
where $a_{q,j}(T)$ are temperature-dependent interpolation coefficients. Here, we consider a Gaussian radial basis function,
\begin{equation}
\phi(d)=\exp\left(-\frac{d^2}{2b^2}\right),
\label{eq:rbf_kernel}
\end{equation}
where $d$ is the Euclidean distance in the latent space and $b$ controls the spatial extent of the correction around each material. Smaller values of $b$ produce more localized corrections, while larger values distribute the corrections over broader regions of the latent space. The bandwidth is prescribed separately for each functional role to accommodate differences in the spacing of admissible materials in the latent space. Within each role, the same bandwidth is used for thermal conductivity, specific heat capacity, and density corrections.
The Gaussian RBF bandwidths are fixed at $b=0.183$ for thermal insulation and $b=4.361$ for structural backing throughout the numerical studies.

\begin{figure*}[pos=!tbp]
    \centering
    \includegraphics[width=0.7\linewidth]{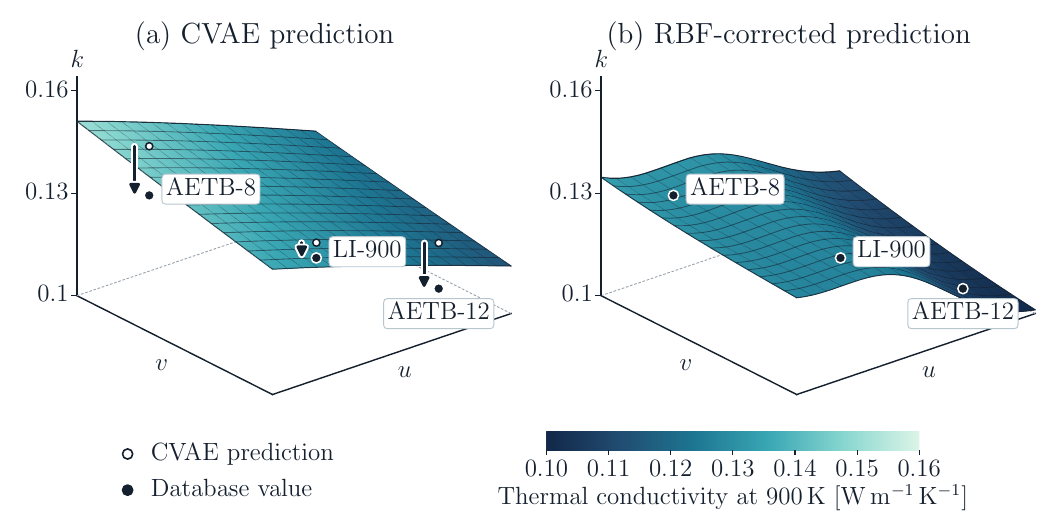}
    \caption{Thermal conductivity at \(900\,\mathrm{K}\) on a latent-space plane through LI-900, AETB-8, and AETB-12 before (a) and after (b) RBF correction.}
    \label{fig:rbf-surface}
\end{figure*}

To reproduce the prescribed corrections at the catalog coordinates, the interpolation coefficients satisfy
\begin{equation}
\mathbf{K}\;\mathbf{a}_q(T)=\mathbf{e}_q(T),
\label{eq:rbf_system}
\end{equation}
where
\begin{align}
K_{ij}&=\phi\left(\|\boldsymbol{\xi}^{(i)}-\boldsymbol{\xi}^{(j)}\|\right),\\
\mathbf{a}_q(T)&=\left[a_{q,1}(T),\ldots,a_{q,N_{c,r}}(T)\right]^{\mathsf T},\\
\mathbf{e}_q(T)&=\left[e_{q,1}(T),\ldots,e_{q,N_{c,r}}(T)\right]^{\mathsf T}.
\end{align}
For distinct catalog coordinates, the Gaussian interpolation matrix is positive definite and admits a unique solution in exact arithmetic~\cite{wu1993local}. Since the latent coordinates are independent of temperature, the interpolation matrix remains unchanged as temperature varies and is therefore factorized once using Cholesky decomposition for each fixed set of admissible materials.

Defining the vector of radial basis functions as
\begin{equation}
\boldsymbol{\phi}(\boldsymbol{\xi})=
\left[\phi\left(\|\boldsymbol{\xi}-\boldsymbol{\xi}^{(1)}\|\right),\ldots,\phi\left(\|\boldsymbol{\xi}-\boldsymbol{\xi}^{(N_{c,r})}\|\right)\right]^{\mathsf T},
\end{equation}
the corrected thermal property can be written compactly as
\begin{equation}
q^*(\boldsymbol{\xi},T)=\hat{q}(\boldsymbol{\xi},T)\exp\left[\boldsymbol{\phi}(\boldsymbol{\xi})^{\mathsf T}\mathbf{K}^{-1}\mathbf{e}_q(T)\right].
\label{eq:catalog_consistent_decoder}
\end{equation}
By construction, at the latent coordinates of any catalog material $j$,
\begin{equation}
q^*(\boldsymbol{\xi}^{(j)},T)=q_j^{\mathrm{ref}}(T).
\label{eq:catalog_consistency}
\end{equation}
The same correction procedure is applied to density, independently of temperature.

The correction is constructed over temperature intervals supported by the corresponding reference property models. For a fixed set of catalog materials, the common supported temperature interval defines the domain over which all reconstruction residuals can be evaluated without extrapolation. The correction enforces consistency with the reference property models used to construct the admissible material sets. Consequently, its accuracy remains subject to the uncertainties and limitations of the underlying source data and their corresponding property representations.

The corrected representation remains differentiable with respect to the latent coordinates, allowing the design sensitivities to be computed through automatic differentiation. Unlike a correction applied after material selection, the proposed correction directly influences the physical response and its sensitivities throughout optimization. Consequently, when the optimizer reaches the coordinates of an existing catalog material, its performance is evaluated using the corresponding reference properties rather than their CVAE approximations.

The proposed formulation establishes database consistency without introducing additional terms into the CVAE training objective. The CVAE provides the underlying continuous material representation, while the RBF correction enforces agreement with known material properties. 
The RBF correction is constructed separately for each functional role over the common supported temperature interval of its admissible materials. At each database material coordinate, the corrected properties recover the corresponding reference property models. Intermediate latent representations allow continuous exploration of material behavior between database entries, although their physical realizability is not established by the present formulation.

Figure~\ref{fig:rbf-surface} illustrates the effect of the RBF correction on thermal conductivity at \(900\,\mathrm{K}\). We consider a plane passing through the latent coordinates of LI-900, AETB-8, and AETB-12, parameterized by the in-plane coordinates \(u\) and \(v\). The arrows in Fig.~\ref{fig:rbf-surface}(a) indicate the discrepancies between the CVAE predictions and the database values. As shown in Fig.~\ref{fig:rbf-surface}(b), the RBF correction eliminates these discrepancies while preserving a smooth variation in conductivity between materials. The correction uses four admissible insulation materials, including LI-2200, whose latent coordinate lies outside the displayed plane.
\section{Differentiable Transient Thermal Solver}
\label{sec:thermal_solver}
In this section, we develop a one-dimensional differentiable transient thermal solver to integrate the learned material representation into gradient-based TPS design.

\subsection{Governing Equations and Boundary Conditions}
We adopt a one-dimensional through-thickness thermal model, supported by the comparative studies of Myers et al.~\cite{myers2000parametric}, who reported differences in peak structural temperatures of less than \(1.12~\mathrm{K}\) between one- and two-dimensional transient analyses of LI-900, AETB-8, and AETB-12 ceramic-tile systems.

Within each layer \(i\), the one-dimensional nonlinear heat conduction equation is expressed in enthalpy form~\cite{koric2006efficient} as
\begin{align}
\rho_i\frac{\partial h_i(T)}{\partial t}
&= \frac{\partial}{\partial x}\left(k_i(T)\frac{\partial T}{\partial x}\right),
\label{eq:nonlinear_heat_rad}\\
h_i(T)
&= \int_{T_{\mathrm{ref}}}^{T} c_{p,i}(\theta)\,\mathrm{d}\theta,
\end{align}
where \(\rho_i\) is the constant density, \(k_i(T)\) is the thermal conductivity, \(c_{p,i}(T)\) is the specific heat, and \(h_i(T)\) is the specific enthalpy relative to \(T_{\mathrm{ref}}\). Temperature and conductive heat flux are continuous across layer interfaces under the assumption of perfect thermal contact.

With \(x\) measured inward from the exposed surface, the boundary conditions account for prescribed thermal loading, nonlinear surface radiation~\cite{bathe1979finite,lu2023finite}, and an adiabatic rear surface:
\begin{align}
 -\left.k_1(T)\frac{\partial T}{\partial x}\right|_{x=0} &= q_{\mathrm{abs}}(t)-\varepsilon\sigma\left[T(0,t)^4-T_\infty^4\right]\\
 &\equiv q_{\mathrm{net}}\bigl(T(0,t),t\bigr) \nonumber
,\\
 \left.\frac{\partial T}{\partial x}\right|_{x=L} &= 0,
\label{eq:nonlinear_heat_rad_bc}
\end{align}
Where, \(L\) is the total stack thickness, \(q_{\mathrm{abs}}\) is the prescribed absorbed heat flux, \(\varepsilon\) is the exposed-surface emissivity, \(T_\infty\) is the radiative surroundings temperature, and \(\sigma\) is the Stefan-Boltzmann constant. Temperatures in the radiation law are expressed in kelvin. The initial temperature field is prescribed as \(T(x,0)=T_0(x)\).

\subsection{Numerical Discretization and Solution}

The governing equations are discretized using the Galerkin finite-element method and backward-Euler time integration~\cite{bathe1979finite,koric2006efficient}. Continuous, piecewise-linear finite elements with shared nodes at material interfaces ensure temperature continuity, while assembly enforces flux balance in the weak form. 
Each layer of thickness $d_i$ is divided into $n_i$ elements of length $\ell_i=d_i/n_i$, with prescribed time steps $\Delta t_n=t_n-t_{n-1}$. 

For a nodal basis function \(N_a\), the assembled residual per unit cross-sectional area is
\begin{align}
R_a^n ={}&
\sum_i \int_{\Omega_i} N_a\,\rho_i\left[h_i(T_h^n)-h_i(T_h^{n-1})\right]\,\mathrm{d}x
\nonumber\\
&+ \Delta t_n \sum_i \int_{\Omega_i}\frac{\mathrm{d}N_a}{\mathrm{d}x}\,k_i(T_h^n)\frac{\partial T_h^n}{\partial x}\,\mathrm{d}x
\nonumber\\
&- \Delta t_n N_a(0)\,q_{\mathrm{net}}\bigl(T_h^n(0),t_n\bigr)=0,
\label{eq:thermal_discrete_residual}
\end{align}
where $T_h^n$ is the finite-element temperature field at $t_n$ and $\Omega_i$ is the interval occupied by layer $i$. The spatial integrals over each element are evaluated using three point  Gauss-Legendre quadrature. Conductivity and surface radiation  are evaluated at the new time level, while thermal storage is  computed from the enthalpy increment between the two time levels.

Each time step is initialized using the preceding temperature field and solved by Newton iteration~\cite{bathe1979finite}. Since the discretization is one-dimensional and we use linear finite elements, the assembled tangent matrix is tridiagonal. We exploit this structure by directly assembling its three diagonals and solving the resulting linear system using a tridiagonal solver implemented in JAX~\cite{jax2018github,padhy2026pill}. This structure requires storage proportional to the number of spatial degrees of freedom and allows the Newton system to be solved with linear computational complexity.
The consistent  linearization accounts for the temperature dependence of both thermal conductivity and specific enthalpy, as well as the nonlinear radiation boundary condition. The latter contributes $4\Delta t_n\varepsilon\sigma[T_h^n(0)]^3$ to the exposed-node diagonal of the tangent matrix~\cite{bergheau2013finite}. A backtracking line search is employed to ensure sufficient residual reduction while maintaining temperatures within the supported material-property range of each layer.

Convergence is assessed using both the nodal residual norm and the discrete energy balance. For an adiabatic rear surface, the change in stored energy must equal the net heat supplied to the exposed surface over each time step, within the solver tolerance.

\subsection{Sensitivity Analysis}
\label{sec:sensitivity_analysis}
Sensitivities are obtained by applying the implicit function theorem to the converged time-step equations~\cite{blondel2022efficient}, thereby avoiding differentiation through the Newton iterations. Let $\mathbf{T}_n$ denote the nodal temperature vector and $\mathbf{p}$ the design parameters. At points where the residual is differentiable and the tangent matrix is nonsingular, a perturbation satisfies
\begin{equation}
\underbrace{\frac{\partial \mathbf{R}^n}{\partial \mathbf{T}^n}}_{\mathbf{J}_n}
\,\delta\mathbf{T}^n
=
-\frac{\partial \mathbf{R}^n}{\partial \mathbf{T}^{n-1}}\,\delta\mathbf{T}^{n-1}
-\frac{\partial \mathbf{R}^n}{\partial \mathbf{p}}\,\delta\mathbf{p}.
\label{eq:thermal_implicit_sensitivity}
\end{equation}
A custom Jacobian-vector product (JVP) implemented in JAX evaluates this relation over the converged temperature history. Since the residual at each time step depends only on the current and preceding temperature fields, the linearized transient system has a block lower bidiagonal structure. 

In reverse mode, the corresponding discrete adjoint system is solved by backward substitution in time, requiring a tridiagonal solve with $\mathbf{J}_n^{\mathrm{T}}$ at each contributing time step. The derivatives of the residual with respect to the design parameters are obtained through automatic differentiation. A reference implementation employing checkpointing to reduce memory requirements is also used for numerical verification~\cite{farrell2013automated}.

For integration with the material representation developed in Section~\ref{sec:cvae}, the thermal properties of each layer undergoing material optimization are expressed in terms of its temperature-independent latent coordinates $\boldsymbol{\xi}_i$ as
\begin{align}
k_i(T;\boldsymbol{\xi}_i)
&= {k}^*(\boldsymbol{\xi}_i,T),\\
h_i(T;\boldsymbol{\xi}_i)
&= \int_{T_{\mathrm{ref}}}^{T}{c}^*_p(\boldsymbol{\xi}_i,\theta)\,\mathrm{d}\theta,\\
\rho_i(\boldsymbol{\xi}_i)
&= {\rho}^*(\boldsymbol{\xi}_i),
\end{align}
where \({k}^*\), \({c}^*_p\), and \({\rho}^*\) are the discrepancy-corrected thermal properties. Specific enthalpy is obtained by analytically integrating a piecewise-polynomial approximation of the corrected specific heat capacity. The resulting representation is constructed once per material design, reused throughout the transient analysis, and remains differentiable with respect to the latent coordinates.

The design parameters can therefore be expressed as
\begin{equation}
\mathbf{p} = \left[\boldsymbol{\xi}_1^{\mathsf T},\ldots,\boldsymbol{\xi}_{N_l}^{\mathsf T},d_1,\ldots,d_{N_l}\right]^{\mathsf T},
\end{equation}
where $N_l$ is the number of layers. For layers with prescribed materials or thicknesses, the corresponding parameters are held fixed or omitted from the design vector. Variations in the latent coordinates modify the temperature-dependent constitutive behavior, while variations in layer thicknesses update the element lengths without 
changing mesh connectivity. Differentiating the residual with respect to these parameters couples the learned material representation with the transient thermal response, providing the basis for simultaneous material and thickness optimization. Appendix~\ref{app:solver_verification} provides details on verification studies of the differentiable thermal solver in terms of spatial and temporal convergence, sensitivity accuracy, and energy conservation.
\section{Integrated Material and Thickness Optimization} \label{sec:optimization}

The continuous material representation and differentiable thermal solver developed in the preceding sections enable material selection and layer thicknesses to be optimized simultaneously. Rather than selecting materials before determining their thicknesses, the proposed framework explores both design spaces jointly to account for the interactions between material properties, layer geometry, and transient thermal response.

\subsection{Optimization Formulation}

We consider a multilayer TPS with a prescribed arrangement of functional roles. Each designable layer is associated with a set of admissible materials and prescribed thickness bounds. The design variables are the latent-space interpolation coefficients $\mathbf{w}$ and normalized layer thicknesses $\mathbf{s}$, which parameterize the latent material coordinates $\boldsymbol{\xi}_i$ and physical layer thicknesses $d_i$, respectively.
The objective is to minimize the areal mass of the designable layers while satisfying thermal and geometric constraints throughout the heating and cooling cycle. The optimization problem is formulated as
\begin{equation}
\begin{aligned}
\underset{\mathbf{w},\mathbf{s}}{\operatorname{minimize}}
\quad & f \equiv \frac{M}{M_0}=\frac{1}{M_0}\sum_{i \in \mathcal{D}}\rho_{r_i}^*(\boldsymbol{\xi}_i)d_i,\\
\text{subject to}\quad
& \mathbf{R}^n(\mathbf{T}^n,\mathbf{T}^{n-1},\mathbf{p})=\mathbf{0}, \quad \forall n,\\
& g_{\mathrm{rear}}^{}\leq 0,\\
& \boldsymbol{\xi}_i\in\mathcal{Z}_{r_i}, \quad \forall i,\\
& T_i^{\min}\leq T_h^n(x)\leq T_i^{\max}, \quad \forall x\in\Omega_i,\ \forall n,i,\\
& d_i^{\min} \leq d_i \leq d_i^{\max}, \quad \forall i\in\mathcal{D},
\end{aligned}
\label{eq:optimization_problem}
\end{equation}

where $\mathcal{D}$ denotes the set of designable layers, $M_0$ is their reference areal mass, $\rho_{r_i}^{*}$ is the discrepancy-corrected density, and $\mathcal{Z}_{r_i}$ denotes the admissible latent material space associated with the functional role $r_i$ of layer $i$. The constraint $g_{\mathrm{rear}}$ limits the maximum rear-surface temperature throughout the heating and cooling cycle. Layers with prescribed materials and thicknesses contribute a constant mass and are retained in the thermal analysis. The temperature bounds restrict the thermal response to the common supported temperature interval of the admissible material-property models and, where applicable, their service-temperature limits.
The thickness bounds impose geometric requirements.

\begin{figure}[pos=!b]
    \centering
    \includegraphics[width=\linewidth]{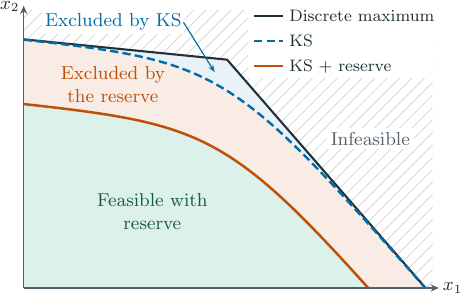}
    \caption{Schematic illustration of the conservatism introduced by KS aggregation and the temperature reserve.}
    \label{fig:ks-design-space}
\end{figure}

To ensure that the temperature at the rear-surface ($x=L$) remains below the allowable temperature $T_{\mathrm{allow}}$ throughout the heating and cooling cycle, the rear-surface temperature constraint is defined in its exact discrete form as
\begin{equation}\label{eq:g_rear}
g_{\mathrm{rear}}(\mathbf{p}) = \frac{\displaystyle\max_{0\leq n\leq N_t} T_h^n(L,\mathbf{p})}{T_{\mathrm{allow}}}-1 \leq 0,
\end{equation}
where $N_t$ is the number of time increments. 

In this paper, we consider two approaches for evaluating the constraint of Eq.~\eqref{eq:g_rear}:

\textit{1) Direct maximum evaluation.}
When the maximum rear-surface temperature occurs at a unique `active' time step $n^*$, the corresponding constraint sensitivity is given by
\begin{equation}\label{eq:g_rear_sens}
\frac{d g_{\mathrm{rear}}}{d\mathbf{p}} = \frac{1}{T_{\mathrm{allow}}}\frac{d T_h^{n^*}(L)}{d\mathbf{p}}, \qquad n^* = \underset{n}{\arg\max}\; T_h^n(L).
\end{equation}
The sensitivity is evaluated using the discrete adjoint formulation developed in Section~\ref{sec:thermal_solver}. The direct maximum is piecewise differentiable and may become nonsmooth when multiple time steps attain the same maximum temperature or the active time step is unknown a priori. 

\textit{2) Smooth maximum approximation.}
To avoid potential nonsmoothness associated with changes in the active time step during optimization, the maximum in Eq.~\eqref{eq:g_rear} can be approximated using the differentiable Kreisselmeier-Steinhauser (KS) function~\cite{poon2007adaptive}. The resulting constraint is expressed as
\begin{equation}\label{eq:KS}
\begin{aligned}
g_{\mathrm{KS}} &= \frac{1}{\kappa}\ln\left(\sum_{n=0}^{N_t}\exp(\kappa g_n)\right) + \frac{\Delta T_{\mathrm{res}}}{T_{\mathrm{allow}}} \leq 0,\\
g_n &= \frac{T_h^n(L)}{T_{\mathrm{allow}}}-1,
\end{aligned}
\end{equation}
where $\kappa=600$ controls the accuracy of the approximation and $\Delta T_{\mathrm{res}}$ is a prescribed temperature reserve to account for numerical discretization errors. As illustrated in Fig.~\ref{fig:ks-design-space}, the KS function provides a smooth upper bound on the discrete maximum, introducing a degree of conservatism that decreases with increasing $\kappa$. The temperature reserve further tightens the constraint by effectively reducing the allowable rear-face temperature by $\Delta T_{\mathrm{res}}$. This additional margin mitigates the risk of constraint violation due to underestimation of the peak temperature on the optimization discretization.

The optimization problem is primarily solved using the Method of Moving Asymptotes (MMA)~\cite{svanberg1987method}, with sensitivities obtained through automatic and implicit differentiation as described above, as well as in Section~\ref{sec:thermal_solver}.

\subsection{Role-Constrained Continuous Material Optimization}\label{sec:role_constrained_optimization}

\begin{figure}[pos=!tbp]
    \centering
    \includegraphics[width=0.95\linewidth]{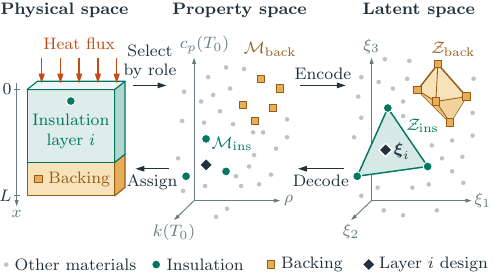}
    \caption{Schematic of role-constrained material selection and interpolation across physical, property, and latent spaces.}
    \label{fig:role-constrained-spaces}
\end{figure}

Different TPS layers serve different functional roles and therefore require distinct material characteristics. Although the CVAE is trained on the complete set of 35 eligible materials, the admissible materials for a particular design problem are selected according to their functional suitability, available property data, and applicable temperature limits. Each functional role $r$ is associated with a subset $\mathcal{M}_r$ of the material database. The corresponding admissible latent space is defined as the convex hull of the encoded coordinates of these materials,

\begin{equation}
\mathcal{Z}_r=\operatorname{conv}\left\{\boldsymbol{\xi}^{(j)}:j\in\mathcal{M}_r\right\},
\end{equation}
where $\boldsymbol{\xi}^{(j)}$ denotes the encoded coordinates of material $j$ in the database. Figure~\ref{fig:role-constrained-spaces} illustrates how the functional role of each layer determines the admissible material subset and its corresponding convex hull in latent space.

The latent coordinates of each layer \(i\) with functional role \(r_i\) are expressed as a convex combination of its admissible material coordinates,
\begin{equation} \label{eq:convex_combination}
\boldsymbol{\xi}_i=\sum_{j\in\mathcal{M}_{r_i}}w_{ij}\boldsymbol{\xi}^{(j)}, \qquad
w_{ij}\geq 0,\qquad \sum_j w_{ij}=1.
\end{equation}
For a layer with \(N_i\) admissible materials, the final interpolation coefficient is eliminated as \(w_{iN_i}=1-\sum_{j=1}^{N_i-1}w_{ij}\), leaving only bound and inequality constraints on the independent material interpolation coefficients.

When the minimum admissible thickness depends on the material selection, the lower thickness bound is expressed in terms of the material interpolation coefficients as
\begin{equation} \label{eq:thickness_lower_bound}
d_i^{\min}(\mathbf{w}_i) =
\sum_{j\in\mathcal{M}_{r_i}} w_{ij}d_{ij}^{\min},
\end{equation}
where $d_{ij}^{\min}$ denotes the minimum admissible thickness of material $j$ in layer $i$, accounting for both layer-specific and material-specific restrictions. When all admissible materials share the same minimum thickness, the lower bound becomes independent of the material interpolation coefficients.

It is important to note that the material interpolation coefficients parameterize the admissible latent space and do not represent physical material mixtures. This formulation allows each layer to explore a continuous material space while restricting the search to regions associated with its intended function. The convex-hull parameterization permits intermediate material representations and does not, by itself, guarantee convergence to an existing database material. 

When discrete material selection is required, the admissible latent space can be progressively restricted to the vicinity of existing database materials. Using the Gaussian radial basis function introduced in Eq.~\eqref{eq:rbf_kernel}, we define a material proximity constraint for each sublayer as
\begin{equation}\label{eq:material_proximity}
\max_{j\in\mathcal{M}_{r_i}} \exp\left(-\frac{\|\boldsymbol{\xi}_i-\boldsymbol{\xi}^{(j)}\|_2^2}{2b^2}\right) \geq \eta,
\end{equation}
where \(\eta\in[0,1]\) controls the required proximity to an admissible database material. For \(\eta=0\), the entire admissible latent space remains accessible, whereas \(\eta=1\) requires the latent coordinates to coincide with those of an existing database material. A continuation strategy can therefore be employed to progressively increase \(\eta\), facilitating the transition from continuous material exploration to discrete material selection.

For each layer undergoing material optimization, the discrepancy-corrected properties defined in Section~\ref{sec:discrepancy_correction} are evaluated as
\begin{align}
k_i(T)&=k_{r_i}^*(\boldsymbol{\xi}_i,T),\\
h_i(T)&=\int_{T_{\mathrm{ref}}}^{T}c_{p,r_i}^*(\boldsymbol{\xi}_i,\theta)\,\mathrm{d}\theta,\\
\rho_i&=\rho_{r_i}^*(\boldsymbol{\xi}_i).
\end{align}
Layers with prescribed materials are evaluated directly using their reference property models.

\subsection{Simultaneous Thickness Optimization}\label{sec:thickness_optimization}

Material selection and layer thicknesses are coupled since changes in material properties influence the thickness required to satisfy thermal performance constraints. To account for this interaction, the thickness of each layer is parameterized as
\begin{equation}
d_i=s_i d_i^0,
\end{equation}
where \(d_i^0\) is the reference thickness and \(s_i\) is a dimensionless design variable.

\begin{figure}[pos=!tbp]
    \centering
    \includegraphics[width=\columnwidth]{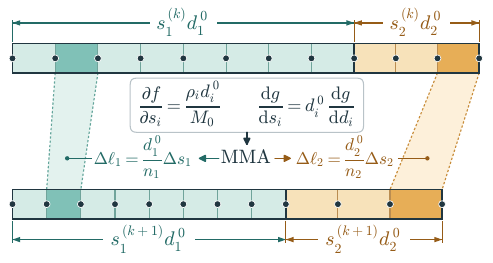}
    \caption{Adjoint-based thickness optimization and corresponding mesh updates between successive iterations \(k\) and \(k+1\).}
    \label{fig:mesh_update}
\end{figure}

Figure~\ref{fig:mesh_update} illustrates how the computational mesh evolves during thickness optimization. Each layer consists of \(n_i\) equally sized elements of length \(\ell_i=s_i d_i^0/n_i\). Between successive optimization iterations, a change in the normalized thickness \(\Delta s_i=s_i^{(k+1)}-s_i^{(k)}\) uniformly changes the element lengths by
\begin{equation}
\Delta\ell_i=\frac{d_i^0}{n_i}\Delta s_i,
\end{equation}
preserving mesh connectivity and eliminating the need for remeshing.

The sensitivities with respect to the normalized thicknesses follow directly from the chain rule. For the normalized areal mass \(f=M/M_0\) and a differentiable thermal constraint \(g\), respectively,
\begin{align}
\frac{\partial f}{\partial s_i} &=\frac{\rho_i d_i^0}{M_0},\\
\frac{\mathrm{d}g}{\mathrm{d}s_i} &=d_i^0\frac{\mathrm{d}g}{\mathrm{d}d_i},
\end{align}
where the latter accounts for the dependence of the transient thermal response on the layer geometry through the discrete adjoint formulation developed in Section~\ref{sec:sensitivity_analysis}.

The material-dependent lower bound in Eq.~\eqref{eq:thickness_lower_bound} further couples material selection and thickness optimization through the constraint
\begin{equation}
\frac{d_i^{\min}(\mathbf w_i)}{d_i^0} \leq s_i\leq \frac{d_i^{\max}}{d_i^0}.
\end{equation}

When required, a maximum total thickness may also be imposed, as in Sections \ref{sec:example1} and \ref{sec:example2},
\begin{equation}
\sum_{i=1}^{N_l}d_i\leq L_{\max}.
\end{equation}

\subsection{Multistart Gradient-Based Optimization}

The nonlinear coupling between material properties, layer thicknesses, and thermal response leads to a nonconvex optimization landscape. Preliminary investigations using different gradient-based optimizers and continuation strategies revealed substantial sensitivity to initialization, with optimization often converging to distinct local optima. Thus, we adopt a multistart strategy to explore different regions of the design space~\cite{mirzendehdel2026storx}.

Initial designs are generated using both existing database materials and intermediate latent representations. Material interpolation coefficients are sampled uniformly from all feasible combinations. Initial layer thicknesses are also uniformly selected within their prescribed bounds, and samples that violate the geometric constraints are rejected. Each design is evaluated using a forward thermal simulation to determine its mass and feasibility.

To balance initial design quality and diversity, starting points are selected based on their mass and separation in the design space. The normalized distance between two designs \(a\) and \(b\) is defined as
\begin{equation}
d(a,b)=\sqrt{
\sum_{i=1}^{N_l}\frac{\|\boldsymbol{\xi}_i^{(a)}-\boldsymbol{\xi}_i^{(b)}\|_2^2}{d_{r_i}^2}
+\sum_{i=1}^{N_l}\left(\frac{d_i^{(a)}-d_i^{(b)}}{d_i^{\max}-d_i^{\min}}\right)^2},
\end{equation}
where \(d_{r_i}\) is the maximum distance between eligible database material coordinates for role \(r_i\). The normalization makes differences in material coordinates and thicknesses comparable.

\begin{figure}[pos=!b]
    \centering
    \includegraphics[width=\linewidth]{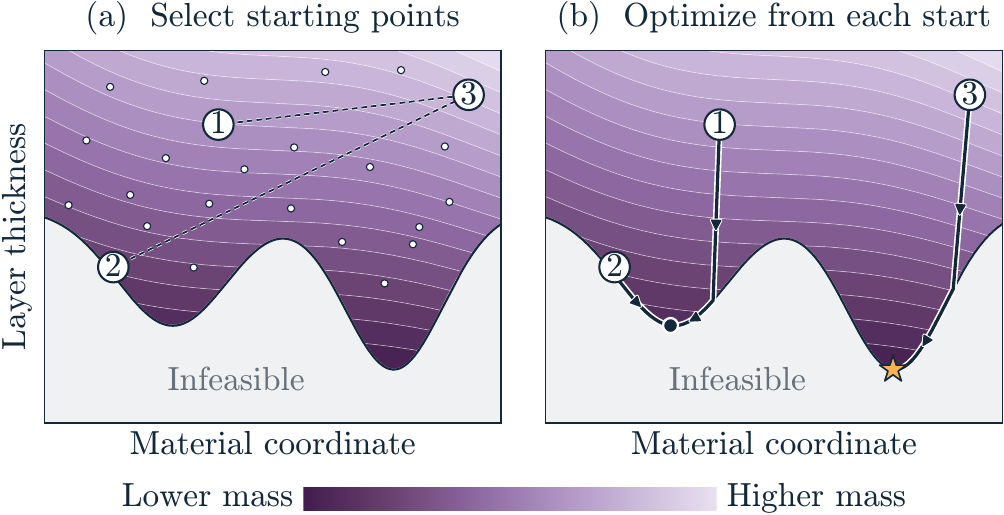}
    \caption{Schematic of multistart optimization. (a) Selection of starting points and (b) optimization trajectories. The star marks the lightest feasible solution found.}
    \label{fig:multistart}
\end{figure}

The reference design and the lightest remaining feasible sampled design are selected first. Additional starting points are selected to maximize their minimum distance from the previously selected designs. Independent MMA optimizations are then performed from these starting points, and the lightest feasible solution is retained.

Figure~\ref{fig:multistart} illustrates the multistart strategy on a simplified design space involving a material coordinate and a layer thickness. We first select the reference design (1) and the lightest feasible sampled design (2). We then select a third design (3) that maximizes its minimum distance from the two previously selected designs, as illustrated by the dashed lines in Fig.~\ref{fig:multistart}(a). 
The illustrative paths in Fig.~\ref{fig:multistart}(b) show the first two starts reaching the same local minimum and the third reaching a lighter local minimum despite having the highest initial mass.

\subsection{Integrated Optimization Algorithm} \label{sec:optimization_algorithm}

Algorithm~\ref{alg:tps_optimization} summarizes the integrated material and thickness optimization procedure. For each selected initialization, the independent material interpolation coefficients \(\mathbf w\) and normalized layer thicknesses \(\mathbf s\) define the optimization variables. At each iteration, the material interpolation coefficients determine the latent coordinates and corresponding discrepancy-corrected material properties, while the normalized thicknesses determine the physical layer thicknesses and finite-element geometry, as described in Sections~\ref{sec:role_constrained_optimization} and \ref{sec:thickness_optimization}, respectively.
The resulting material properties and geometry are used to evaluate the areal mass and transient thermal response. Automatic and implicit differentiation provide the objective and constraint sensitivities with respect to \(\mathbf w\) and \(\mathbf s\), enabling MMA to update both sets of variables within a single optimization loop without retraining the CVAE or estimating sensitivities through finite differences.

\begin{algorithm}[b]
\caption{Integrated material and thickness optimization}
\label{alg:tps_optimization}
\begin{algorithmic}[1]
\Require Trained CVAE, material database, layer roles, thermal loading, reference design, and design constraints
\Ensure Optimized material coordinates $\boldsymbol{\xi}^*$ and thicknesses $\boldsymbol{d}^*$
\State $\{\mathcal{Z}_r\} \gets \Call{AdmissibleRegions}{\{\mathcal{M}_r\}}$
\State $\{\Delta_q\} \gets \Call{DiscrepancyCorrection}{\mathrm{CVAE},\{\mathcal{M}_r\}}$
\State $\{\mathbf{w}^{(a)},\mathbf{s}^{(a)}\} \gets \Call{SelectInitialDesigns}{}$
\For{each selected initialization $a$}
    \State $(\mathbf{w},\mathbf{s}) \gets (\mathbf{w}^{(a)},\mathbf{s}^{(a)})$
    \While{termination criteria are not met}
        \State $\boldsymbol{\xi} \gets \Call{MaterialCoordinates}{\mathbf{w}}$
        \State $\boldsymbol{d} \gets \Call{LayerThicknesses}{\mathbf{s},\boldsymbol{d}^0}$
        \State $(k^*,c_p^*,\rho^*) \gets \Call{CorrectedDecoder}{\boldsymbol{\xi},\{\Delta_q\}}$
        \State $\mathbf{T} \gets \Call{ThermalSolve}{k^*,c_p^*,\rho^*,\boldsymbol{d}}$
        \State $(f,\mathbf{g}) \gets \Call{EvaluateDesign}{\mathbf{T},\rho^*,\boldsymbol{d},\mathbf{w}}$
        \State $(\nabla f,\nabla\mathbf{g}) \gets \Call{Sensitivities}{\mathbf{w},\mathbf{s},\mathbf{T}}$
        \State $(\mathbf{w},\mathbf{s}) \gets \Call{MMA}{\mathbf{w},\mathbf{s},f,\mathbf{g},\nabla f,\nabla\mathbf{g}}$
    \EndWhile
    \State Store candidate design and termination diagnostics
\EndFor
\State Apply study-specific refinement and verification
\State $(\boldsymbol{\xi}^{*},\mathbf{d}^{*})
\gets \Call{SelectBestDesign}{\text{accepted candidates}}$
\end{algorithmic}
\end{algorithm}

Sequential least squares programming (SLSQP) is also employed in selected studies for fixed-material thickness optimization and further refinement of MMA solutions. For each initialization, MMA convergence is declared when the prescribed feasibility tolerances are satisfied and the first-order stationarity residual falls below $\varepsilon_{\mathrm{stat}}$. This residual measures the maximum predicted first-order decrease in normalized areal mass over bounded, normalized design directions satisfying the linearized active constraints.
Optimization may terminate upon reaching the prescribed iteration or evaluation limit, or when further design updates are limited by numerical precision. Candidate designs are subsequently evaluated according to the verification and acceptance criteria of each numerical study, including spatial and temporal refinement.

\section{Numerical Studies}
\label{sec:results}

\subsection{Material-Geometry Coupling}
\label{sec:example1}

To investigate the benefits of simultaneous material and thickness optimization, let us consider a two-layer TPS comprising a thermal insulation layer and a structural backing. The exposed surface is subjected to a \(120\,\mathrm{s}\) squared-sine heat-flux pulse with a peak magnitude of \(30\,\mathrm{kW\,m^{-2}}\). The initial and ambient temperatures are \(303.15\,\mathrm{K}\), the surface emissivity is 0.85, and the rear surface is adiabatic. The allowable rear-surface temperature is \(373\,\mathrm{K}\). A \(\Delta T_{\mathrm{res}}=5\,\mathrm{K}\) numerical margin is introduced during optimization to account for spatial and temporal discretization errors.
\begin{figure}[pos=b]
\centering
\includegraphics[width=\linewidth]{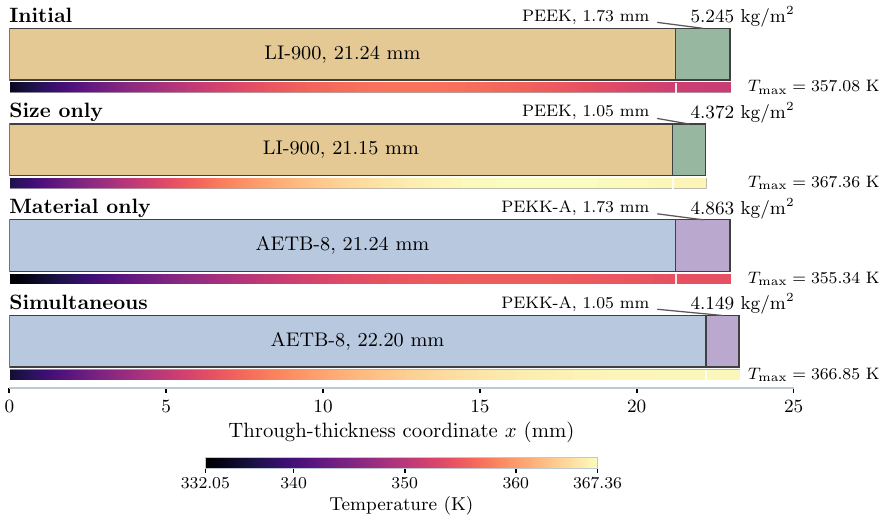}
\caption{Initial and optimized TPS configurations with corresponding through-thickness temperature distributions at \(t=438\,\mathrm{s}\). Layer thicknesses are drawn to scale, and all temperature distributions share a common color scale.}
\label{fig:example1_configurations}
\end{figure}
\begin{figure}[pos=b]
\centering
\includegraphics[width=\columnwidth]{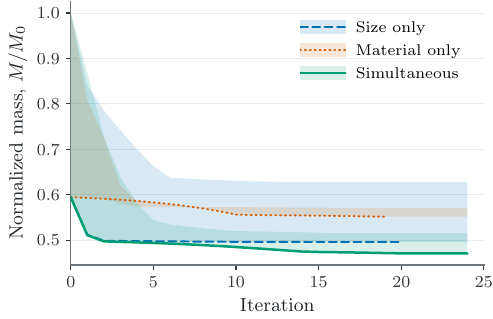}
\caption{Optimization convergence for the three design strategies. Shaded regions indicate the range across three initializations, while the curves represent the runs achieving the lowest final mass.}
\label{fig:example1-convergence}
\end{figure}
\begin{table}[!t]
\centering
\caption{Initial and optimized areal masses (\(\mathrm{kg\,m^{-2}}\)) for the three optimization strategies. Initial thicknesses (mm) are listed in insulation/backing order.}
\label{tab:example1-mass}
\small
\setlength{\tabcolsep}{3pt}
\begin{tabular}{@{}ccccc@{}}
\toprule
 \shortstack{Initial materials \\ (Initial thicknesses)}  & Initial & \shortstack{Size\\only} & \shortstack{Material\\only} & \shortstack{Simultaneous} \\
\midrule
\shortstack[c]{LI-900 / Ti-6Al-4V\\(15.00 / 1.50)} & 8.818 & 5.420 & 5.020 & \textbf{4.149} \\[3pt]
\shortstack[c]{LI-900 / PEEK\\(21.24 / 1.73)} & 5.245 & 4.372 & 4.863 & \textbf{4.149} \\[3pt]
\shortstack[c]{AETB-12 / Al 2219\\(20.13 / 1.14)} & 7.089 & 5.537 & 5.032 & \textbf{4.549} \\
\bottomrule
\end{tabular}
\end{table}

\begin{figure*}[t]
\centering
\includegraphics[width=\linewidth]{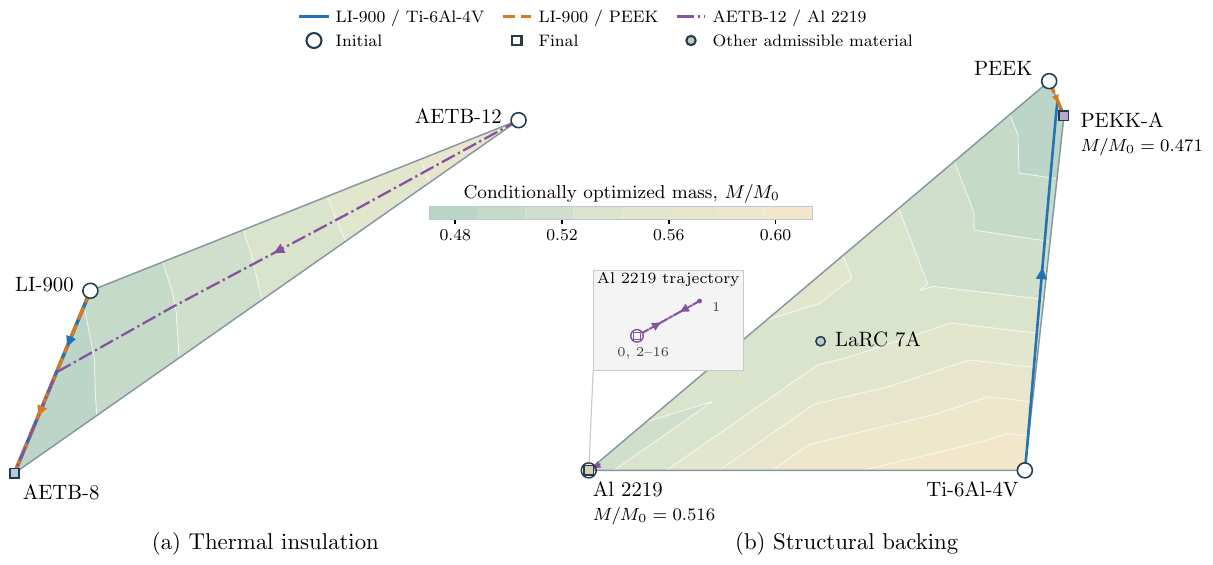}
\caption{Material optimization trajectories for three initial configurations in the (a) insulation and (b) backing latent spaces, overlaid on conditionally optimized areal mass contours. The inset shows the departure from and return to Al 2219.}
\label{fig:combined_material_trajectories}
\end{figure*}

The insulation and backing thicknesses are bounded by 8-24 and 0.4-\(2.5\,\mathrm{mm}\), respectively, with a maximum total thickness of \(26\,\mathrm{mm}\). The reference design consists of LI-900 insulation and Ti-6Al-4V backing, with thicknesses of 15 and \(1.5\,\mathrm{mm}\), respectively, and an areal mass of \(M_0=8.818\,\mathrm{kg\,m^{-2}}\), as shown in Fig.~\ref{fig:example1_configurations}.

Following the multistart strategy described in Section~\ref{sec:optimization}, five initial designs are generated and screened, from which three feasible designs are selected based on mass and diversity. Three optimization strategies are investigated for each initialization: (1) size-only optimization with fixed materials, (2) material-only optimization with fixed thicknesses, and (3) simultaneous material and thickness optimization. All nine runs use identical MMA settings with \(\varepsilon_{\mathrm{stat}}=2.5\times10^{-4}\), limits of 40 iterations, and 50 forward thermal solves per start.

Figure~\ref{fig:example1_configurations} compares the initial and optimized TPS configurations and their through-thickness temperature distributions at \(t=438\,\mathrm{s}\). Size-only optimization reduces the backing thickness while retaining the original materials, whereas material-only optimization selects AETB-8 and PEKK-A, reducing both mass and temperature at the original thicknesses. Simultaneous optimization takes advantage of this improved thermal performance by redistributing thickness between the two layers, increasing the insulation thickness while reducing the backing thickness. Interestingly, \textit{the lightest design is also the thickest}, illustrating that minimizing mass does not necessarily imply minimizing total thickness. The temperature distributions further demonstrate the importance of accounting for the interaction between material properties and layer geometry during optimization.

Figure~\ref{fig:example1-convergence} presents the convergence histories, while Table~\ref{tab:example1-mass} summarizes the optimized areal masses.  For all three initializations, simultaneous optimization produces lighter designs than either restricted strategy. The lightest simultaneous design achieves mass reductions of 5.09\% and 14.68\% relative to the best size-only and material-only designs, respectively. These results demonstrate the benefit of jointly optimizing material properties and layer thicknesses rather than treating them independently.


The material optimization trajectories are shown in Fig.~\ref{fig:combined_material_trajectories}, where the background contours represent the conditionally optimized normalized areal mass. At each sampled point in the projected latent space, the material coordinates are held fixed while the remaining design variables are optimized subject to the thermal and geometric constraints. The backing material is fixed to PEKK-A in the insulation plot, and the insulation material is fixed to AETB-8 in the backing plot.
All three simultaneous runs converge to AETB-8 insulation, despite starting from different materials. However, the backing selection is sensitive to initialization. Two runs select printed PEKK-A and converge to nearly identical designs with an areal mass of \(4.149\,\mathrm{kg\,m^{-2}}\), whereas the third briefly explores neighboring latent coordinates before returning to Al 2219-T8XX, resulting in a 9.6\% heavier design. This behavior illustrates the presence of competing local optima and motivates the use of multistart optimization. Notably, all three simultaneous solutions correspond to existing materials in the database without explicitly enforcing discrete material selection or requiring post-optimization snapping.

\subsection{Temperature-Dependent Material Representation}
\label{sec:example2}

\begin{figure}[pos=t]
    \centering
    \includegraphics[width=\columnwidth]{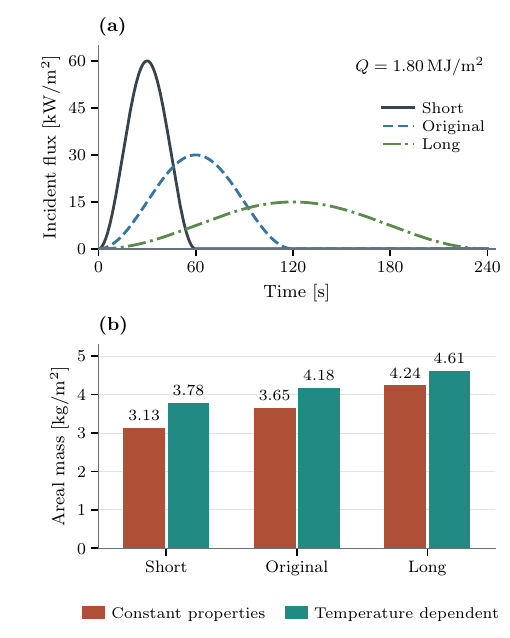}
    \caption{(a) Incident heat-flux profiles with equal integrated energy and (b) optimized areal masses for both material representations.}
    \label{fig:example2_loading_mass}
\end{figure}

In this example, we examine how temperature-dependent material properties affect optimal TPS design under different transient thermal loads. The two-layer TPS configuration, admissible materials, and geometric constraints from the previous example in Section~\ref{sec:example1} are retained. 
Three incident heat-flux histories with heating durations of 60, 120, and \(240\,\mathrm{s}\) and corresponding peak heat fluxes of 60, 30, and \(15\,\mathrm{kW/m^2}\) are considered, as shown in Fig.~\ref{fig:example2_loading_mass}(a). The profiles are constructed such that the integrated incident energy remains constant at \(1.80\,\mathrm{MJ/m^2}\), allowing the influence of the temporal distribution of heating to be investigated.

For each loading condition, simultaneous material selection and thickness optimization is performed using two material representations. In the first, thermal conductivity and specific heat capacity are evaluated at a fixed reference temperature of 300~K and remain constant throughout the thermal analysis. In the second, both properties are evaluated at the local temperature throughout the spatial and temporal domains. Both formulations employ the same trained CVAE, material admissibility constraints, and nonlinear radiative boundary condition. 

For each loading condition and material representation, optimization is performed from the three initial configurations considered in the previous example, resulting in 18 optimization runs. Each coarse-grid solution is subsequently used to initialize optimization on a refined grid with twice as many elements in each layer and time steps of 1.5, 6, and \(12\,\mathrm{s}\). The \(\Delta T_{\mathrm{res}} = 5\,\mathrm{K}\) numerical reserve in the KS constraint is retained, and selected MMA solutions are further refined using SLSQP.

For the original 120~s pulse, the lightest converged temperature-dependent design satisfying the database constraints comprised AETB-8 and printed PEKK-A, with an areal mass of $4.18~\mathrm{kg\,m^{-2}}$.

Figure~\ref{fig:example2_loading_mass}(b) and Table~\ref{tab:example2_thicknesses} compare the optimal areal masses and layer thicknesses obtained using the two material representations for each loading condition. Both formulations yield progressively thicker insulation and backing layers as the heating duration increases, despite identical incident energy. All six designs select AETB-8 insulation and printed PEKK-A backing. 
However, neglecting temperature dependence results in designs with $17.2\%$, $12.7\%$, and $8.1\%$ lower areal masses for the short, original, and long pulses, respectively. Accounting for temperature dependence increases the optimal insulation thickness by 2.95, 2.71, and \(1.05\,\mathrm{mm}\) for the short, original, and long pulses, respectively. These results demonstrate that temperature-dependent material properties can substantially influence optimal layer sizing even when the selected materials remain unchanged.

\begin{figure}[pos=!tbp]
    \centering
    \includegraphics[width=\columnwidth]{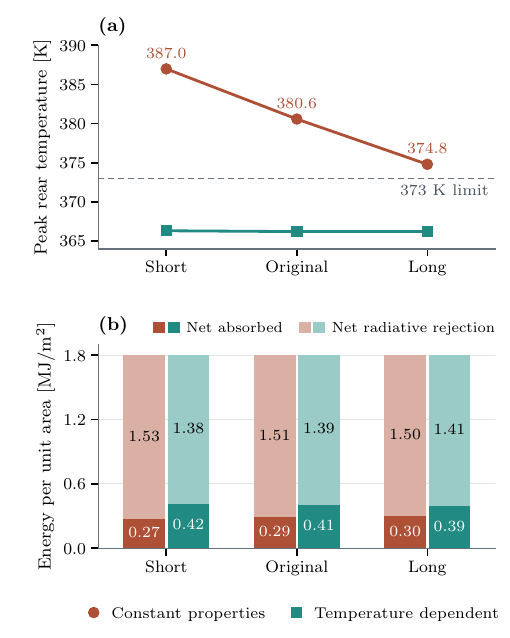}
    \caption{(a) Peak rear-surface temperatures reevaluated using interpolated source data and (b) partition of incident energy into net absorbed energy and net radiative rejection at fixed geometry and material identities.}
    \label{fig:example2_feasibility_energy}
\end{figure}

To assess thermal feasibility, the six selected designs are reevaluated using the same piecewise-linear interpolants of thermal conductivity and specific heat capacity used to generate their CVAE training trajectories, bypassing the CVAE decoder. As shown in Fig.~\ref{fig:example2_feasibility_energy}(a), all three designs obtained using constant properties exceed the allowable rear-surface temperature of 373~K, with violations of 14.0, 7.6, and 1.8~K for the short, original, and long pulses, respectively. In contrast, the designs obtained using temperature-dependent properties remain thermally feasible under all three loading conditions. Thus, the apparent mass savings obtained using constant properties come at the expense of thermal feasibility.
\begin{table}[t]
    \centering
    \caption{Optimized insulation and backing thicknesses in mm.}
    \label{tab:example2_thicknesses}
    \begin{tabular}{lcccc}
        \toprule
        & \multicolumn{2}{c}{Constant} & \multicolumn{2}{c}{Temperature-dependent} \\
        \cmidrule(lr){2-3}\cmidrule(lr){4-5}
        Pulse & $d_1$ & $d_2$ & $d_1$ & $d_2$ \\
        \midrule
        Short    & 17.20 & 0.75 & 20.15 & 0.97 \\
        Original & 19.65 & 0.91 & 22.36 & 1.06 \\
        Long     & 22.95 & 1.05 & 24.00 & 1.24 \\
        \bottomrule
    \end{tabular}
\end{table}
One mechanism contributing to these discrepancies is the interaction between temperature-dependent thermal conductivity and the nonlinear radiative boundary condition. Since the thermal conductivity of AETB-8 increases with temperature, using its room-temperature value underestimates heat penetration into the insulation and consequently overestimates the exposed-surface temperature. Because radiative emission scales with the fourth power of the absolute surface temperature, \(q_{\mathrm{rad}}\propto T_s^4\), even a small overestimation of the surface temperature can substantially increase the predicted radiative heat rejection. This leads to an underestimation of the net absorbed energy and rear-surface temperature, ultimately resulting in an undersized TPS.

Figure~\ref{fig:example2_feasibility_energy}(b) illustrates this mechanism by comparing the energy partition predicted by both material representations for each design optimized using constant properties. For the short pulse, the constant-property formulation predicts a radiative heat rejection of \(1.53\,\mathrm{MJ/m^2}\), leaving \(0.27\,\mathrm{MJ/m^2}\) absorbed by the TPS. Accounting for temperature dependence reduces the radiative heat rejection to \(1.38\,\mathrm{MJ/m^2}\), increasing the net absorbed energy to \(0.42\,\mathrm{MJ/m^2}\). Across the three heating profiles, accounting for temperature dependence increases the net absorbed energy by 0.15, 0.12, and \(0.09\,\mathrm{MJ/m^2}\), respectively.

\subsection{Simultaneous Material Selection and Sizing of Multilayer Insulation}
\label{sec:example3}

Next, let us revisit the multilayer TPS introduced in Fig.~\ref{fig:tps_example} to investigate whether its mass can be reduced while maintaining its original thermal performance. We also investigate whether the proposed continuous material representation can efficiently determine the number, arrangement, and thicknesses of distinct material regions within the insulation.

The original TPS consists of six layers with a total thickness of 31.2048~mm and an areal mass of \(12.1176~\mathrm{kg/m^2}\). The 25~mm LI-900 insulation layer is subdivided into \(N\) sublayers, each with independently adjustable material coordinates and thickness. The remaining five layers are unchanged. Four insulation materials are considered, namely LI-900, LI-2200, AETB-8, and AETB-12. Each sublayer can independently select any of these materials, allowing material sequencing to emerge through optimization.

The objective is to minimize the insulation areal mass while limiting the total insulation thickness to \(25\,\mathrm{mm}\) and imposing a minimum thickness of \(1\,\mathrm{mm}\) on each sublayer. The thermal loading and boundary conditions from Fig.~\ref{fig:tps_example} are retained, and the simulation duration is extended to \(3600\,\mathrm{s}\) to capture delayed temperature peaks. The allowable rear-surface temperature is set to the peak temperature of the original design, approximately \(346.26\,\mathrm{K}\). To enable direct comparison with the baseline, the exact temperature constraint in Eq.~\eqref{eq:g_rear} is employed without an additional temperature reserve. Five initial designs are considered for each \(N\in\{2,3,4,6,8\}\).

To recover discrete material designs, the material proximity constraint introduced in Eq.~\eqref{eq:material_proximity} is imposed on each insulation sublayer. The optimization begins with \(\eta=0\), followed by successive continuation stages with \(\eta=0.90,\ 0.99,\) and \(1\). Each stage is initialized using the solution of the preceding stage. 

Each continuation stage employs MMA with \(\varepsilon_{\mathrm{stat}}=2.5\times10^{-4}\) and a maximum of 38 iterations. The lowest-mass feasible design satisfying the material proximity constraint and verified using the reference material properties is retained for each \(N\).

In this example and Section~\ref{sec:example4}, we investigate how much the insulation mass can be reduced without exceeding the peak rear-surface temperature of the original design. To enable direct comparison with the baseline, we replace the KS constraint in Eq.~\eqref{eq:KS} with \(\max_n T_{\mathrm{rear}}(t_n)\le T_{\mathrm{allow}}\), where the maximum is taken over all simulated time steps. No numerical margin \( \Delta T_{\mathrm{res}}\) is imposed, and feasibility is assessed using an absolute tolerance of \(10^{-8}\,\mathrm{K}\).
MMA used \(\varepsilon_{\mathrm{stat}}=2.5\times10^{-4}\) and a limit of 38 iterations per stage, and fixed-material SLSQP sizing used stopping tolerance \(=2\times10^{-9}\) with a 45-iteration limit.

\begin{figure*}[t]
    \centering
    \includegraphics[width=\textwidth]{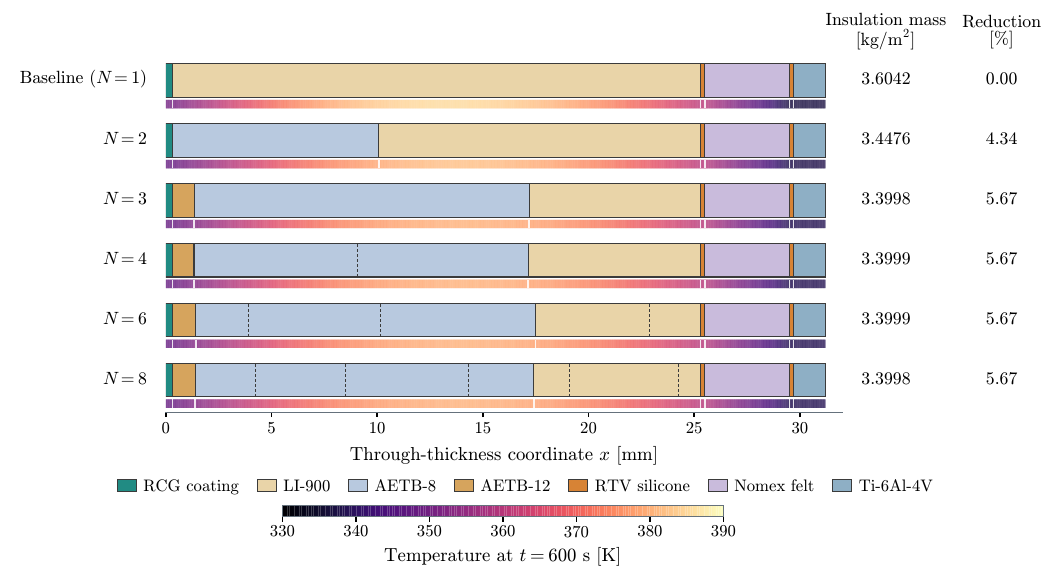}
    \caption{Baseline and optimized TPS layer configuration for increasing numbers of insulation sublayers, \(N\). Dashed lines separate adjacent sublayers of the same material. The narrow bands show the corresponding temperature distributions at \(t=600~\mathrm{s}\).}
    \label{fig:example3_layer_configuration}
\end{figure*}

\subsubsection{Material selection and sequencing}
Figure~\ref{fig:example3_layer_configuration} shows the lowest-mass feasible design for each number of sublayers. For \(N=2\), the optimizer places AETB-8 on the hot side and LI-900 on the cold side, reducing the insulation mass by 4.34\%. It is interesting to note that reversing the optimal two-sublayer sequence (not shown), while preserving each material's thickness, increases the peak rear-surface temperature by 1.11~K, exceeding the allowable limit.

Introducing a third sublayer further reduces the insulation mass by allowing a thin region of AETB-12 near the exposed surface. Interestingly, AETB-12 is \(50\%\) denser than AETB-8 but exhibits lower thermal conductivity at temperatures above approximately \(533\,\mathrm{K}\). Its placement near the exposed surface, where temperatures exceed \(1000\,\mathrm{K}\), is consistent with this high-temperature advantage. Introducing approximately \(1\,\mathrm{mm}\) of AETB-12 allows the thickness of the lighter AETB-8 region to increase from 9.8 to \(15.9\,\mathrm{mm}\), while reducing the required LI-900 thickness from 15.2 to \(8.1\,\mathrm{mm}\). Consequently, \textit{introducing a denser material leads to a lighter overall design.}

Increasing the number of independently optimized sublayers beyond three yields essentially the same TPS configuration. As shown in Fig.~\ref{fig:example3_layer_configuration}, adjacent sublayers select identical materials, resulting in three distinct regions comprising approximately \(1\,\mathrm{mm}\) of AETB-12, \(16\,\mathrm{mm}\) of AETB-8, and \(8\,\mathrm{mm}\) of LI-900. This configuration reduces the insulation mass by \(5.67\%\) and the total TPS mass by \(1.69\%\) while maintaining the original thermal performance. Thus, both the number of distinct material regions and their spatial arrangement emerge through optimization without prescribing either in advance.

\subsubsection{Comparison with discrete material optimization}\label{sec:example3-discrete}
To assess solution quality and computational efficiency, we compare the proposed method with an exhaustive search over material sequences followed by continuous thickness optimization for each sequence. Since adjacent sublayers of identical materials constitute a single physical region under the assumption of perfect thermal contact, we eliminate redundant material sequences. Given \(M\) candidate materials, the first region admits \(M\) material choices, while each subsequent region admits \(M-1\) choices by excluding the material assigned to the preceding region. The total number of material sequences with up to \(N\) regions is therefore
\begin{equation}
    N_{\mathrm{seq}}=\sum_{i=1}^{N}M(M-1)^{i-1}.
    \label{eq:material_sequences}
\end{equation}
For each material sequence, the layer thicknesses are optimized using SLSQP with a stopping tolerance of \(2\times10^{-9}\) and a maximum of 45 iterations per initialization.

For the four candidate materials considered here, the number of sequences increases from 16 for \(N=2\) to 160 for \(N=4\) and 13,120 for \(N=8\). In comparison, the proposed CVAE-based formulation requires only \(N[(M-1)+1]=NM\) independent design parameters. Consequently, the number of continuous design parameters increases linearly with the number of sublayers, whereas the number of discrete material sequences increases exponentially.

\begin{figure}[pos=!tbp]
    \centering
    \includegraphics[width=\columnwidth]{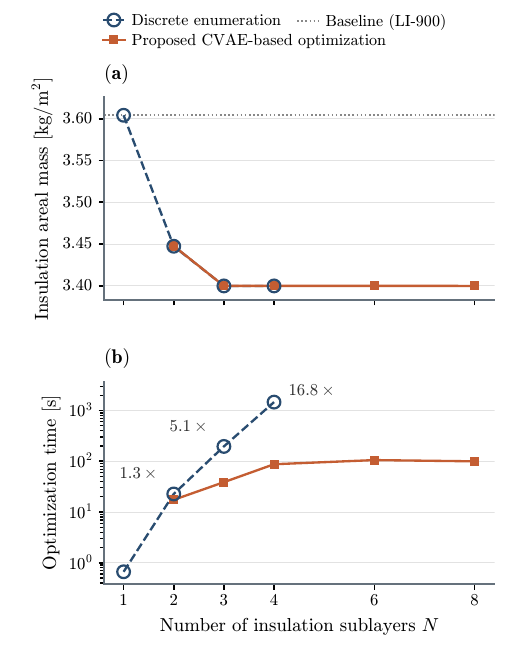}
    \caption{Comparison of exhaustive search and CVAE-based optimization in terms of (a) insulation areal mass and (b) computational time.}
    \label{fig:example3_scalability}
\end{figure}

Figure~\ref{fig:example3_scalability}(a) compares the best feasible designs obtained using both approaches. Exhaustive search is performed for up to four material regions. In all three comparisons, the proposed method recovers the same material sequence as the best discrete solution, with relative differences in insulation mass below \(0.01\%\). All reported continuous solutions correspond directly to materials in the database and satisfy the thermal constraint when reevaluated using the original temperature-dependent material properties, without material substitution or thickness reoptimization.

Figure~\ref{fig:example3_scalability}(b) compares the cumulative computational time required for exhaustive material sequence enumeration with the total optimization time of the five continuous initializations for each \(N\). Both approaches employ the same thermal solver and are executed on the CPU of a Dell Pro Max 16 Premium laptop equipped with an Intel Core Ultra 9 285H processor and 64 GB of RAM. Compilation and warm-up times are excluded from the comparison. For \(N=4\), exhaustive search requires \(1467.6\,\mathrm{s}\), compared with \(87.5\,\mathrm{s}\) for the proposed method, corresponding to a computational speedup of \(16.8\times\). Even with eight independently optimized sublayers, the proposed method requires only \(99.9\,\mathrm{s}\) and recovers essentially the same three-region configuration.


\subsection{Functionally Grade Material Distribution}
\label{sec:example4}

In Section~\ref{sec:example3}, we prescribed the number of insulation sublayers and optimized their material selection and thicknesses. Here, we retain the same TPS configuration, loading conditions, candidate materials, and thermal performance requirements while allowing the material properties to vary continuously through the insulation thickness. The material proximity constraint introduced in Section~\ref{sec:example3} is initially omitted to permit unrestricted exploration of the admissible latent material space.

We first investigate the effect of B-spline refinement by placing the two interior knots at the interfaces of the lowest-mass three-region design from the discrete search in Section~\ref{sec:example3-discrete}.
We then assess discrete material recovery using uniform and hot-face-clustered knots, with both knot locations and initial material distributions chosen independently of the previous solution.

\subsubsection{Continuous material grading}

We parameterize the spatial distribution of material weights using cubic B-splines~\cite{prautzsch2002bezier},
\begin{equation}
    w_m(\bar{x})=\sum_{j=1}^{N_c}B_{j,3}(\bar{x})W_{jm},
    \label{eq:fgm_weights}
\end{equation}
where \(\bar{x}=x/L_{\mathrm{ins}}\in[0,1]\) is the normalized
through-thickness coordinate, with \(x\) measured from the hot
face of the insulation and \(L_{\mathrm{ins}}\) denoting the
insulation thickness, \(N_c\) is the number of control points,
and \(W_{jm}\) is the weight of material \(m\) at control point \(j\).

B-splines have been used to represent spatially varying material compositions in heterogeneous objects and functionally graded structures~\cite{yang2007b,lieu2017modeling}. We allow the material coordinates to vary freely within the admissible latent region, including intermediate representations that do not correspond to existing database materials. 
For the thermal analysis, the material interpolation coefficients are evaluated at the midpoint of each discretization cell, and the corresponding temperature-dependent properties are obtained using the RBF-corrected CVAE decoder.

As in Eq.~\eqref{eq:convex_combination}, the latent material coordinates are defined as a convex combination of the candidate material coordinates using spatially varying weights, \(\boldsymbol{\xi}(\bar{x})=\sum_{m=1}^{M}w_m(\bar{x})\boldsymbol{\xi}_m\), where \(M\) is the number of candidate materials. We simultaneously optimize the control-point weights \(\mathbf{W}=[W_{jm}]\) and the insulation thickness \(L_{\mathrm{ins}}\) to minimize the insulation areal mass. The resulting optimization problem is
\begin{equation}
\begin{aligned}
    \underset{\mathbf{W},L_{\mathrm{ins}}}{\operatorname{minimize}}
    \quad & L_{\mathrm{ins}}\int_0^1
    \rho^*(\boldsymbol{\xi}(\bar{x}))\,\mathrm{d}\bar{x} \\
    \text{subject to}\quad
    & T_{\mathrm{rear}}^{\max}\leq T_{\mathrm{allow}},\\
    & 1\,\mathrm{mm} \leq L_{\mathrm{ins}} \leq 25\,\mathrm{mm},\\
    & \sum_{m=1}^{M}W_{jm}=1,\quad j=1,\ldots,N_c,\\
    & W_{jm}\geq 0,\quad \forall j,m.
\end{aligned}
\label{eq:fgm_optimization}
\end{equation}

\begin{figure}[pos=t]
    \centering
    \includegraphics[width=\columnwidth]{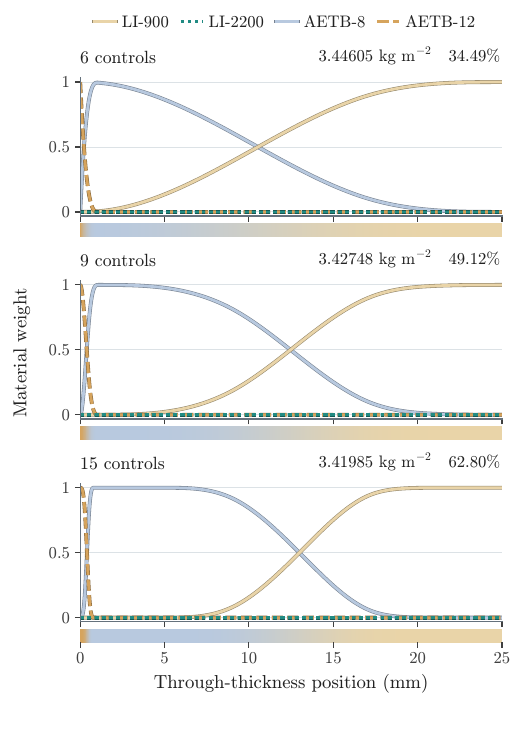}
    \caption{Influence of B-spline refinement on the optimized material distribution. Percentages indicate the fraction of insulation thickness with a single material weight of at least 0.95.}
    \label{fig:example4_refinement}
\end{figure}

Figure~\ref{fig:example4_refinement} illustrates the influence of increasing the number of control points from 6 to 15 through successive knot insertion. The initial knot vector includes the two material interfaces obtained in Section~\ref{sec:example3}. Increasing the number of control points provides greater flexibility in the spatial distribution of materials.

Interestingly, increasing the flexibility of the continuous material representation leads to increasingly distinct material regions. As the number of control points increases from 6 to 15, the fraction of the insulation thickness with a dominant material weight of at least 0.95 increases from \(34.49\%\) to \(62.80\%\), while the insulation areal mass decreases from 3.45 to \(3.42\,\mathrm{kg/m^2}\). The transition between AETB-8 and LI-900 also becomes progressively narrower, despite the absence of an explicit constraint promoting discrete material selection.

\subsubsection{Recovery of the discrete material sequence}

Motivated by this observation, we investigate whether promoting discrete material selection within the continuous formulation can recover the material sequence obtained through exhaustive search in Section~\ref{sec:example3}. We adopt a normalized power projection of the material weights~\cite{berthelot2019mixmatch},
\begin{equation}
    \widetilde{w}_m(\bar{x})=\frac{w_m(\bar{x})^{\betaproj}}{\displaystyle\sum_{q=1}^{M}w_q(\bar{x})^{\betaproj}},
    \label{eq:fgm_projection}
\end{equation}
where \(\betaproj\) is the projection exponent. For \(\betaproj=1\), the original continuously graded formulation is recovered. For fixed material weights, increasing \(\betaproj\) progressively amplifies the contribution of the dominant material while preserving the partition of unity.

\begin{figure}[pos=t]
    \centering
    \includegraphics[width=\columnwidth]{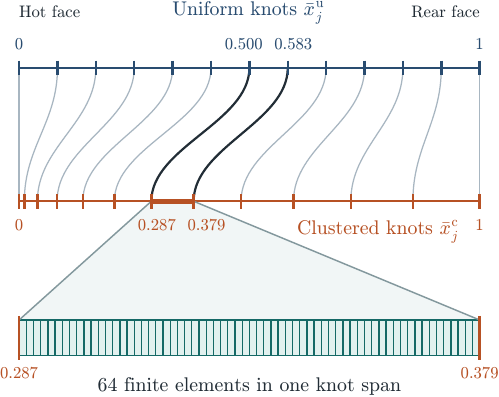}
    \caption{Knot clustering and finite element discretization.}
    \label{fig:knot_clustering}
\end{figure}

\begin{figure}[pos=t]
    \centering
    \begin{subfigure}[t]{\linewidth}
        \centering
        \includegraphics[width=\linewidth]{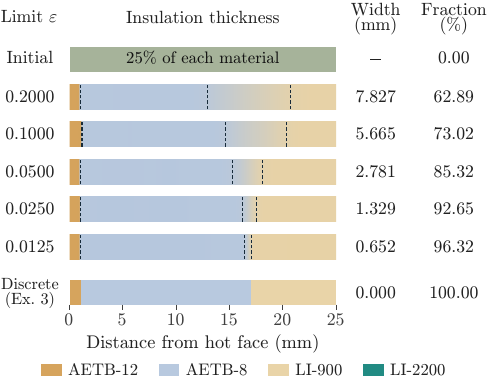}
        \caption{Material distribution.}
        \label{fig:example4_grayness_distribution}
    \end{subfigure}
    \vspace{0.5em}

    \begin{subfigure}[t]{\linewidth}
        \centering
        \includegraphics[width=0.9\linewidth]{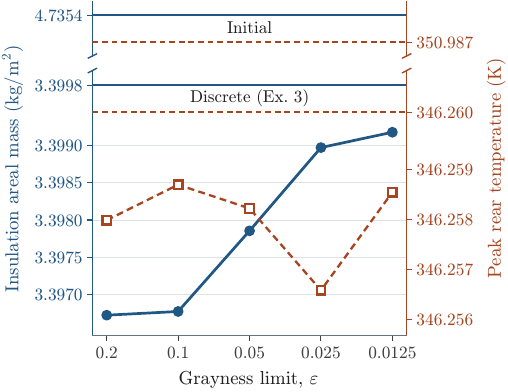}
        \caption{Insulation areal mass and peak rear-surface temperature.}
        \label{fig:example4_grayness_performance}
    \end{subfigure}
    \caption{Effect of the grayness limit \(\varepsilon\) on the insulation design (15 control points, clustered knots, \(\betaproj=32\)). In (a), dashed lines mark the positions where the projected weight of the material on the colder side reaches 10\% and 90\% of the combined projected weight of the adjacent pair. Width denotes the distance between these positions for the AETB-8/LI-900 transition. Fraction denotes the percentage of the insulation thickness for which \(\max_m\widetilde{w}_m\geq0.95\). Panel (b) shows the refined-grid results.}
    \label{fig:example4_grayness}
\end{figure}

To directly control the degree of material discreteness, we introduce an additional constraint on the average grayness of the projected material distribution,
\begin{equation}
    \int_0^1\left(1-\sum_{m=1}^{M}\widetilde{w}_m^2(\bar{x})\right)\,\mathrm{d}\bar{x}\leq\varepsilon,
    \label{eq:fgm_grayness}
\end{equation}
where \(\varepsilon\) is the allowable grayness. The integrand vanishes wherever a single material is selected and increases as the material weights become more evenly distributed.

We use a B-spline parameterization with 15 control points and concentrate the knots near the hot face of the insulation to provide greater spatial resolution in the high-temperature region. The clustered knot positions \(\bar{x}_j^{\mathrm{c}}\) are obtained from the uniformly spaced knot positions \(\bar{x}_j^{\mathrm{u}}\) through the transformation \(\bar{x}_j^{\mathrm{c}}=(\bar{x}_j^{\mathrm{u}})^{1.8}\). 

As illustrated in Fig.~\ref{fig:knot_clustering}, the 12 clustered knot spans define the spatial parameterization of the material distribution. Each span is further subdivided into 64 equal-length finite elements, ensuring that all clustered knots coincide with finite element nodes. The resulting nonuniform insulation mesh comprises 768 elements, with finer resolution near the hot face to capture steep temperature gradients. This discretization allows the thermal response to be resolved at a finer spatial scale than the material parameterization.

We initially assign equal weights to all four candidate materials at each control point, without prescribing the material sequence or interface locations.

We hold \(\betaproj=32\) fixed and successively reduce the grayness limit \(\varepsilon\) through \(0.2\), \(0.1\), \(0.05\), \(0.025\), and \(0.0125\). At each continuation stage, the lowest-mass design satisfying the constraints on both the optimization and refined grids is used to initialize the subsequent stage.

The insulation is initially assigned a uniform thickness of \(25\,\mathrm{mm}\), with equal weights of \(0.25\) assigned to each of the four candidate materials at all 15 control points. This initialization corresponds to the maximum possible grayness of \(0.75\) and requires no prior knowledge of the material sequence or interface locations.

We identify the dominant material at each position as the material with the largest projected weight.
As shown in Fig.~\ref{fig:example4_grayness}(a), the initial design assigns equal weights to all four materials throughout the insulation. Each continuation stage employs MMA with a maximum of 80 iterations. All five continuation stages recover the three-region sequence obtained through exhaustive search in Section~\ref{sec:example3}, comprising AETB-12, AETB-8, and LI-900 from the hot face to the cold face.
As \(\varepsilon\) decreases from \(0.2\) to \(0.0125\), the AETB-8/LI-900 transition narrows from \(7.827\) to \(0.652\,\mathrm{mm}\), and the fraction of the insulation thickness for which \(\max_m\widetilde{w}_m\geq0.95\) increases from \(62.89\%\) to \(96.32\%\).

As shown in Fig.~\ref{fig:example4_grayness}(b), the insulation areal mass decreases from \(4.7354\,\mathrm{kg/m^2}\) for the initial design to \(3.3967\,\mathrm{kg/m^2}\) at \(\varepsilon=0.2\). As \(\varepsilon\) decreases to \(0.0125\), the areal mass increases by \(0.0725\%\) to \(3.3992\,\mathrm{kg/m^2}\), approaching the discrete benchmark of \(3.3998\,\mathrm{kg/m^2}\). The initial peak rear-surface temperature of \(350.987\,\mathrm{K}\) exceeds the allowable temperature of \(346.260\,\mathrm{K}\). Across the five continuation stages, the peak temperature remains below this limit and varies only from \(346.257\) to \(346.259\,\mathrm{K}\). 

\section{Discussion and Limitations}\label{sec:discussion}

In this paper, we introduced a continuous representation of temperature-dependent material properties that enables the integration of material selection into gradient-based design optimization. Since each material is assigned fixed latent coordinates and the decoder is conditioned on temperature, we capture temperature-dependent thermal properties without changing the latent representation of the material. Further, the proposed RBF discrepancy correction ensures that the learned representation reproduces the reference properties of existing database materials at their corresponding latent coordinates while retaining a differentiable representation between them.

The four numerical examples demonstrate complementary capabilities of the proposed framework. Example~\ref{sec:example1} establishes the benefit of simultaneously optimizing material selection and geometry, here layer thicknesses. Example~\ref{sec:example2} demonstrates that neglecting the temperature dependence of material properties can lead to undersized and thermally infeasible designs. In particular, the coupling between temperature-dependent thermal transport and radiative heat rejection highlights how material representation can influence predictions of both the energy absorbed by the TPS and its subsequent thermal response.

Example~\ref{sec:example3} demonstrates the computational advantages of continuous material selection as the number of possible material sequences increases. 
The proposed approach recovers nearly identical designs to those obtained through exhaustive search for the configurations considered, while requiring substantially less computational effort as the number of sublayers increases.
Example~\ref{sec:example4} extends the framework to continuously graded materials and demonstrates that distinct material regions can emerge through optimization. 

Furthermore, the final graded design recovers the material sequence of the discrete benchmark with less than 0.02\% difference in insulation mass, without explicitly prescribing the number of material regions or their ordering.

Several limitations of the present work require further investigation. First, we deliberately restricted the material database to publicly available property data to facilitate reproducibility and open-source distribution of the computational framework. This restriction limits both the number of available materials and the diversity of their temperature-dependent property trajectories. Expanding the database through additional experimental characterization and incorporating materials with more diverse thermal behavior could improve the learned representation and broaden the accessible design space.

Second, although the continuous material representation enables the exploration of intermediate material properties, their physical realizability is not guaranteed. Proximity to an existing material in latent space provides a measure of similarity to the available database entries. Establishing whether a desired combination of properties can be physically realized requires additional information relating material composition, microstructure, and processing conditions to the resulting properties. Incorporating these relationships into the learned representation could extend the proposed framework toward inverse material design and the development of functionally graded materials.

Third, the present thermal analysis is restricted to one-dimensional transient heat conduction, which assumes negligible lateral heat transfer. Extending the formulation to two- and three-dimensional domains would enable the investigation of curved geometries, spatially varying thermal loads, and multidirectional heat transfer. The current formulation also assumes non-ablative materials, temperature-independent density, and perfect thermal contact between adjacent layers. Accounting for thermal expansion, temperature-dependent density, interfacial thermal resistance, and material ablation would extend its applicability to a broader range of thermal protection systems.

Furthermore, the present optimization considers thermal performance and mass without explicitly accounting for mechanical performance. Consequently, thermally feasible designs may be unsuitable under mechanical loading or experience excessive thermally induced stresses. Coupling the thermal analysis with thermoelasticity would enable the simultaneous consideration of thermal protection, structural stiffness, thermal stresses, and material compatibility across interfaces.

Finally, the geometric design variables considered in this work are limited to layer thicknesses. A natural extension is to integrate the continuous material representation into topology optimization, allowing the optimizer to simultaneously determine the structural layout, material distribution, and spatial variation of temperature-dependent properties. Such an extension would enable the design of multifunctional structures in which thermal protection and structural load-bearing requirements are addressed within a unified optimization framework.
\section{Conclusions} \label{sec:conclusions}

In this work, we presented a framework for continuous material selection and gradient-based optimization of thermal protection systems using conditional variational autoencoders. The proposed approach represents materials in a continuous latent space while retaining temperature as an explicit variable in the evaluation of thermal properties. An RBF-based discrepancy correction ensures consistency with existing database materials, and the integration of the learned representation with a differentiable transient thermal solver enables simultaneous optimization of material selection, spatial distribution, and layer thicknesses.

The numerical examples demonstrate the importance of explicitly accounting for temperature-dependent material properties in engineering design. Designs optimized using constant room-temperature properties exceeded the allowable rear-surface temperature by up to \(14.0\,\mathrm{K}\) when reevaluated using temperature-dependent properties. For multilayer systems, the proposed approach recovered designs within 0.01\% of the minimum insulation mass obtained through exhaustive material sequence searches, achieving a computational speedup of approximately \(16.8\times\) for the four-sublayer configuration.

Finally, extending the formulation to continuously graded materials revealed that distinct material regions can emerge through optimization even without explicitly enforcing discrete material selection. With a fixed projection exponent and a progressively tighter grayness limit, the framework reproduced the material sequence of the exhaustive-search benchmark with less than 0.02\% difference in insulation mass, without prescribing the number or ordering of material regions. These results demonstrate the potential of learned continuous material representations to unify discrete material selection and continuous material grading within a common gradient-based design optimization framework.

\appendix
\counterwithin{equation}{section}
\counterwithin{figure}{section}
\counterwithin{table}{section}
\clearpage
\section{Thermal-Property Models and Interpolation Rules} \label{app:models_and_rules}

Table~\ref{tab:thermal_augmentation} summarizes the thermal-property models and interpolation rules used for the 25 source-supported materials. Model coefficients depend on the material state and applicable temperature interval. Here, \(t=T/(1000\,\mathrm{K})\), \(M\) is the molar mass in kg/mol, and \(\alpha_j\) is the thermal diffusivity in direction \(j\). The specific heat capacity of Ti-6Al-4V is represented by a quartic polynomial, with relative RMS and maximum absolute relative errors of 2.16\% and 9.01\%, respectively.

\begin{strip}
\centering
\small
\setlength{\tabcolsep}{3pt}
\captionof{table}{Thermal-property models and interpolation rules
used for the 25 complete source models, organized by database family.}
\label{tab:thermal_augmentation}
\begin{tabularx}{\textwidth}{@{}
    p{0.05\textwidth}
    X
    p{0.3\textwidth}
    p{0.22\textwidth}
    p{0.17\textwidth}
@{}}
\toprule
Family ID & Material subgroup & Rule & Applicability & Source location \\
\midrule

F2 & Steels
& Piecewise-linear $k(T)$ and $c_p(T)$
& M4; 42CrMo4
& \cite[pp.~20-22, Tables~A1,A3]{jardin2020sensitivity} \\

\addlinespace
F3 & PEEK
& $\displaystyle k=\sum_{i=0}^{3}a_iT^i,\qquad c_p=\sum_{i=0}^{3}b_iT^i$
& NASA-tested plate; 300-525~K
& \cite[p.~7, Eqs.~(2),(3); p.~12, Table~2]{kurz2021thermal} \\

\addlinespace
F3 & PEKK-A
& Piecewise-linear $k(T)$ and $c_p(T)$
& Printed quasi-amorphous state; 298.15-413.15~K
& Data: \cite[Fig.~5]{hanemann2025characterization} \\

\addlinespace
F3 & ULTEM 1000, 9075, and CRS 5001 & Piecewise-linear \(k(T)\) and \(c_p(T)\) & Dried bulk grades, \(298.15\)-\(448.15\,\mathrm{K}\) & \cite[Figs.~3 and~5]{stegelmann2018polymer} \\

\addlinespace
F4 & RTV-coated Nomex felt
& $c_p(T)=c_{p,\mathrm{ref}}$
& Source constant retained for the effective material
& Source value retained in the database \\

\addlinespace
F5 & Carbon-carbon composites
& $k_j(T)=\alpha_j(T)\rho c_p(T)$
& Three source models; matched state and direction; interpolated $\alpha_j$, fitted $c_p$
& \cite[Tables~2,5,12]{ohlhorst1997thermal} \\

\midrule
F1-F4 & Empirical conductivity surrogate
& $k=a+bT+cT^2$
& 14 source models; supported intervals; positive curve; checked representation error
& Present work; source data retained in the database \\

\addlinespace
F2 & Empirical Ti-6Al-4V conductivity surrogate
& $k=a+bT+cT^2+dT^3+eT^4$
& Selected source state; 33.33-1144.44~K; same representation screen
& Present work; source data retained in the database \\

\addlinespace
F2 & Empirical Ti-6Al-4V heat-capacity surrogate
& $c_p=a+bT+cT^2+dT^3+eT^4$
& Selected source state; 33.33-1144.44~K; same representation screen
& Present work; source data retained in the database \\

\midrule
F1-F3, F5 & Shomate-form heat capacity
& $\displaystyle c_p=\left(A+Bt+Ct^2+Dt^3+E/t^2\right)/M$
& 16 source models; fitted coefficients; supported intervals; same representation screen
& Form: \cite[p.~16, Eq.~(1)]{zoelle2017enthalpy}; fits: present work \\

\addlinespace
All & Enthalpy
& $h(T)=\int_{T_{\mathrm{ref}}}^{T}c_p(\theta)\,\mathrm{d}\theta$
& All 25 models with a defined reference temperature
& \cite[p.~18]{zoelle2017enthalpy} \\

\addlinespace
All & Density
& $\rho(T)\approx\rho_{\mathrm{ref}}$
& All 25 models assuming negligible volume change
& \cite[p.~6, Sec.~2.2.1]{de2013regression} \\

\bottomrule
\end{tabularx}
\end{strip}

\newpage
\section{Network and Training Hyperparameters}
\label{app:cvae}

\begin{figure*}[t]
    \centering
    \includegraphics[width=0.75\linewidth]{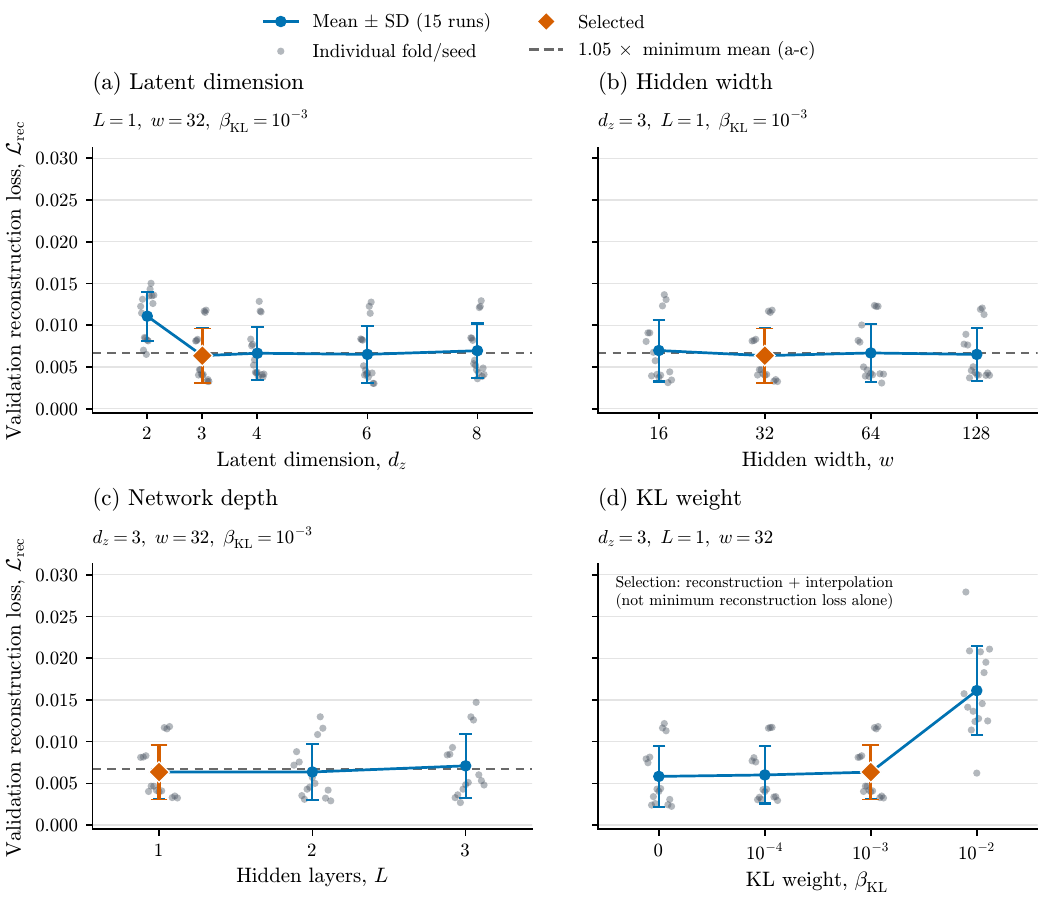}
    \caption{CVAE hyperparameter sensitivity using the expanded database. Results show mean $\pm$ standard deviation across 15 runs. Orange diamonds indicate selected configurations and dashed lines denote the 5\% selection tolerance.}
    \label{fig:architecture_sensitivity}
\end{figure*}

\begin{table}[pos=!bpt]
\centering
\caption{Selected CVAE architecture and training parameters for the expanded material database.}
\label{tab:cvae-parameters}
\begin{tabular}{ll}
\hline
Parameter & Value \\
\hline
Material identities in final fit & $35$ \\
Sample encoder & $5\rightarrow32$ \\
Pooling & Masked mean \\
Posterior head & $33\rightarrow6$ \\
Thermal decoder & $4\rightarrow32\rightarrow2$ \\
Density decoder & $3\rightarrow32\rightarrow1$ \\
Hidden activation & SiLU \\
Latent dimension & $3$ \\
Trainable parameters & $783$ \\
KL weight & $10^{-3}$ \\
Optimizer & Full-batch Adam \\
Learning rate & $10^{-3}$ \\
Adam moments & $(0.9,0.999)$ \\
Adam $\epsilon$ & $10^{-8}$ \\
Model selection budget & $10,000$ steps \\
Final training duration & $9,000$ steps \\
Temperature samples per material & 64 \\
Cross-validation evaluation interval & $250$ steps \\
Numerical precision & Float64 \\
Validation folds & $5$ \\
Split seed & $42$ \\
Training seeds & 42, 43, 44 \\
Primary model seed & 42 \\
\hline
\end{tabular}
\end{table}

Model selection is performed using five-fold cross-validation on the 25 source-supported materials identified in Section~\ref{sec:materialDB}. In each fold, 20 materials are used for training and five for validation. The family-guided augmentation procedure described in Section~\ref{sec:material_models} expands each training set to 30-31 materials using donors drawn exclusively from that fold's training set. Each configuration is evaluated using three random initializations per fold, with identical validation materials used for the original and expanded training sets.

For material $m$ and property $q$, the relative RMS reconstruction error is defined as
\begin{equation}
e_{m,q}=100\sqrt{\frac{1}{n_{m,q}}\sum_{j\in\mathcal{J}_{m,q}}\left(\frac{\hat{q}_{mj}-q_{mj}}{q_{mj}}\right)^2},
\label{eq:rrms}
\end{equation}
where $q_{mj}$ and $\hat{q}_{mj}$ denote the reference and reconstructed values, respectively, and $n_{m,q}$ is the number of valid observations, with $n_{m,\rho}=1$ for density. Validation errors are averaged over the held-out materials and random initializations.

Family-guided augmentation reduces the mean relative RMS reconstruction error in thermal conductivity from 15.37\% to 13.79\% and in density from 6.82\% to 2.86\%, while the error in specific heat capacity increases slightly from 9.00\% to 9.34\%. Given the improvements in conductivity and density reconstruction, we adopt the expanded database for subsequent studies.

Figure~\ref{fig:architecture_sensitivity} summarizes the influence of network architecture and KL weight on validation reconstruction loss. For latent dimension, network width, and network depth, we select the simplest configuration within 5\% of the minimum mean validation loss. The KL weight is selected by considering both reconstruction accuracy and the behavior of decoded properties during interpolation. For $\betaKL=10^{-3}$, thermal conductivity and density remain within their respective endpoint ranges along all 75 interpolation paths obtained from five representative material pairs across the 15 cross-validation runs. Specific heat capacity exhibits excursions along eight paths, with a maximum relative excursion of 0.24\%.

For each cross-validation run, we retain the checkpoint with the lowest validation reconstruction loss. The median training duration corresponding to these checkpoints is 9,000 optimizer steps for the selected configuration. We therefore train the final CVAE from scratch for 9,000 steps on all 35 materials, comprising 25 source-supported and ten family-guided thermal-property sets. Reference densities are source-supported for all materials. Table~\ref{tab:cvae-parameters} summarizes the selected architecture and training parameters. The cross-validation errors are used for model selection and do not constitute independent test estimates.
\section{Solver Verification} \label{app:solver_verification}
\begin{figure*}[t]
    \centering
    \begin{subfigure}[t]{0.32\textwidth}
        \centering
        \includegraphics[width=\linewidth]{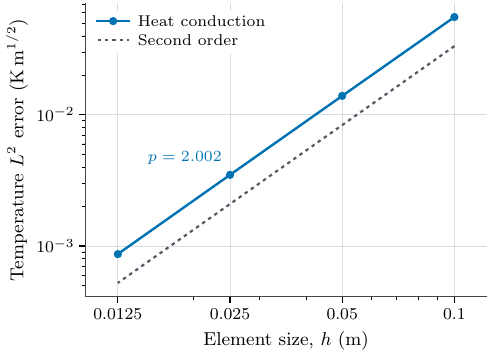}
        \caption{}
        \label{fig:spatial_convergence}
    \end{subfigure}
    \hfill
    \begin{subfigure}[t]{0.32\textwidth}
        \centering
        \includegraphics[width=\linewidth]{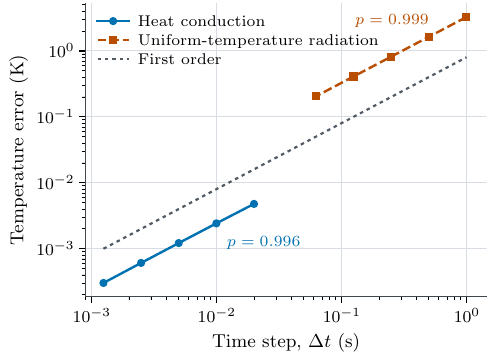}
        \caption{}
        \label{fig:temporal_convergence}
    \end{subfigure}
    \hfill
    \begin{subfigure}[t]{0.32\textwidth}
        \centering
        \includegraphics[width=\linewidth]{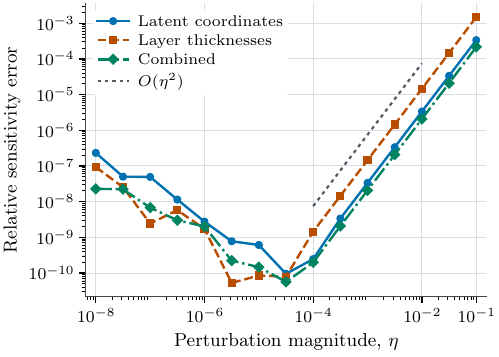}
        \caption{}
        \label{fig:cvae_sensitivity}
    \end{subfigure}
    \caption{Verification of the differentiable transient thermal solver: (a) spatial convergence, (b) temporal convergence, and (c) agreement between adjoint and centered finite-difference sensitivities for latent coordinates and layer thicknesses.}
    \label{fig:solver_verification}
\end{figure*}
We verify the differentiable thermal solver by examining spatial and temporal convergence, sensitivity accuracy, and energy conservation.
Figure~\ref{fig:solver_verification} summarizes the verification results.

Spatial and temporal convergence are assessed using a heat conduction problem with temperature-dependent properties and a prescribed analytical solution. The observed convergence orders are 2.002 in space and 0.996 in time, consistent with the expected second-order spatial accuracy of linear finite elements in the $L^2$ norm and first-order temporal accuracy of backward Euler integration~\cite{thomee2007galerkin}. A separate uniform-temperature radiation benchmark yields a temporal convergence order of 0.999.

Sensitivity verification is performed using a two-layer TPS comprising 15~mm of LI-900 insulation and a 1.5~mm Ti-6Al-4V backing. The response functional $f$ is the time-averaged rear-surface temperature over 360~s, evaluated using the uncorrected CVAE decoder. The design vector $\tilde{\mathbf{p}}$ contains six latent coordinates and two layer thicknesses normalized by their respective baseline values. We consider perturbations in the latent coordinates, layer thicknesses, and both simultaneously.

For a unit direction $\mathbf{d}$ and dimensionless perturbation magnitude $\eta$, the adjoint and centered finite-difference directional derivatives are given by
\begin{align}
D_{\mathrm{adj}}(\mathbf{d}) &= \left(\nabla_{\tilde{\mathbf{p}}} f\right)^{\mathsf{T}}\mathbf{d},\\
D_{\mathrm{FD}}(\eta,\mathbf{d}) &= \frac{f(\tilde{\mathbf{p}}+\eta\mathbf{d})-f(\tilde{\mathbf{p}}-\eta\mathbf{d})}{2\eta}.
\end{align}
The relative sensitivity error is defined as
\begin{equation}
e_{\mathrm{rel}}(\eta,\mathbf{d})=\frac{\left|D_{\mathrm{FD}}(\eta,\mathbf{d})-D_{\mathrm{adj}}(\mathbf{d})\right|}{\left|D_{\mathrm{adj}}(\mathbf{d})\right|}.
\end{equation}

As shown in Fig.~\ref{fig:cvae_sensitivity}, the relative error initially decreases quadratically with decreasing $\eta$, consistent with the accuracy of centered finite differences. For smaller perturbations, numerical cancellation causes the error to increase. All three perturbation cases achieve minimum relative errors on the order of $10^{-11}$.

Energy conservation is verified by comparing the change in stored thermal energy with the cumulative net heat input. The maximum imbalance, normalized by the total absolute net boundary energy transfer, is $4.18\times10^{-14}$. Increasing the number of Gauss-Legendre quadrature points for enthalpy integration from 32 to 64 and 128 produces negligible changes in the thermal response and design sensitivities.

\printcredits
\section*{Declaration of competing interest}
The author declares no competing interests.

\section*{Funding}
This research received no external funding.

\section*{Acknowledgements}
The author gratefully acknowledges the support of the Department of Aerospace Engineering at the University of Kansas.

\section*{Data and code availability}
The material database and source code are publicly available on GitHub at \url{https://github.com/DEL-KU/cvae-tps}.

\section*{Declaration of generative AI and AI-assisted
technologies in the manuscript preparation process}
During the preparation of this work, the author used OpenAI's Astra and Codex Sol High to identify and extract publicly available thermal property data, develop the database schema while preserving data provenance, improve code quality, and refine the manuscript. The author reviewed and edited the resulting content as needed and takes full responsibility for the published article.

\bibliographystyle{elsarticle-num}
\bibliography{references}

\end{document}